\pdfoutput=1
    \documentclass[
               nonacm,       %
               manuscript,  %
               screen,
               ]{acmart}

\setcopyright{acmlicensed}
\copyrightyear{2026}

\usepackage{tikz}

\usepackage{mathtools}
\usepackage{needspace}
\AddToHook{env/lemma/before}{\Needspace{4\baselineskip}}
\AddToHook{env/theorem/before}{\Needspace{4\baselineskip}}

 \AtEndPreamble{%
\theoremstyle{acmplain}
\newtheorem{remark}[theorem]{Remark}
\theoremstyle{acmdefinition}
}

\usepackage{array,booktabs}

\usepackage{hyperref}
\hypersetup{hypertexnames=false}
\usepackage[capitalize,noabbrev]{cleveref}
\crefname{enumi}{item}{items}
\newcommand{\thmcreftype}[1]{\AddToHook{env/#1/begin}{\crefalias{theorem}{#1}}}
\thmcreftype{proposition}\thmcreftype{lemma}\thmcreftype{example}\thmcreftype{remark}

\usepackage{macros}
\begin{document}

\title{Approximating the Values of Concurrent Stochastic Games in Polynomial Time}

\author{Ali Asadi}
\orcid{0009-0005-2839-953X}
\email{ali.asadi@ist.ac.at}
\affiliation{%
	\institution{Institute of Science and Technology Austria (ISTA)}
	\city{Klosterneuburg}
	\country{Austria}
}
\author{Krishnendu Chatterjee}
\orcid{0000-0002-4561-241X}
\email{krishnendu.chatterjee@ist.ac.at}
\affiliation{%
	\institution{Institute of Science and Technology Austria (ISTA)}
	\city{Klosterneuburg}
	\country{Austria}
}
\author{Rasmus Ibsen-Jensen}
\orcid{0000-0003-4783-0389}
\email{r.ibsen-jensen@liverpool.ac.uk}
\affiliation{%
	\institution{University of Liverpool}
	\city{Liverpool}
	\country{UK}
}
\author{Patrick Totzke}
\orcid{0000-0001-5274-8190}
\email{totzke@liverpool.ac.uk}

\affiliation{%
    \institution{University of Liverpool}
    \city{Liverpool}
    \country{UK}
}

\begin{abstract}
We study the value-approximation problem for two-player zero-sum concurrent stochastic games with a number of objectives, including mean payoff and parity.
The game has finitely many states. In each round, the players choose their actions simultaneously and independently.
The current state and the two actions determine the distribution of the next state.
The value at a state is the supremum of the expected payoffs that the first player can guarantee from that state against all strategies of the second player.
We give a deterministic polynomial-time algorithm to approximate the value at every state within any prescribed additive error.
The key step is to solve discounted games with a stopping probability $2^{-M}$ given succinctly by writing $M$ in binary.
The best previous upper bound for limit-average and reachability values was \TFNP.

Our algorithm searches for a vector between a lower and an upper bound on the discounted values, both of which are strict in Shapley's optimality equation.
It never constructs these bounds and only asks, for given vectors, in which direction Shapley's operator moves each coordinate, and an answer may be wrong if that movement is relatively small.
The stopping probability can be doubly-exponentially small, so writing the vectors and the local matrix games in ordinary binary notation can take exponential space.
We show that suitable bounds exist whose entries are sums of few powers of two, that the recent extremal-prices method of OpenAI
can be made to run in time polynomial in the number of these powers and the length of their exponents,
and that all queries can be answered by linear programs with short coefficients.

\end{abstract}

\authorsaddresses{}
\maketitle

\newcommand{\mypar}[1]{\subsubsection*{#1}}

\vfill

\section*{Lean code}
A formalisation of our results in Lean is available at
\url{https://github.com/pazz/2026-concurrent-games-in-ptime-lean}.
\section*{Use of generative AI}
\label{sec:ai}
We declare the use of generative AI tools 
as per the 
\href{https://theoretics.episciences.org/page/submission-information}{\textsc{TheoretiCS}} categories below.

\begin{enumerate}
    \item \emph{Asking the question.} No AI tool was involved.
    \item \emph{Help with the conceptual approach.} Not applicable; the overall
      approach was set up by the authors.
    \item \emph{Central technical contributions.} The main idea arose from
      interactions with generative AI tools and combines~\cite{OAI2026} with the
      authors' own work.
    \item \emph{Writing and exposition.} The abstract and \crefrange{sec:intro}{sec:main-proof} were written by the authors, with AI used for
      polishing. The appendices were generated using AI tools.
    \item \emph{Checking for errors.} AI was used for reviewing, and for the
      Lean formalisation reported in \cref{app:lean}.
    \item \emph{Other supporting tasks.} As in item~5, together with literature
      search, bibliography and \LaTeX{} work.
\end{enumerate}

\clearpage

\section{Introduction}
\label{sec:intro}
We give a polynomial-time algorithm for approximating the values of concurrent stochastic games with a number of objectives, including mean payoff and parity.

\mypar{Concurrent stochastic games}
A \emph{concurrent game} is given by finite sets $\states=\{1,\ldots,n\}$ of states and $\actions,B$ of actions for the two players, called Max and Min,
a transition function $\trans:\states\x\actions\x B\to\dist(\states)$ and rewards $\rew:\states\x\actions\x B\to[0,1]$.
Here $\dist(X)$ denotes the set of probability distributions over a finite set $X$.
All probabilities and rewards are rationals given in binary, and $N_0$ is a common denominator of polynomial length, for example the product of all denominators. For an integer $x\ge1$ let $\bit(x)=1+\lfloor\log_2 x\rfloor$ be the length of its binary representation, and let $\bit(0)=1$.
The game is played in stages $t=0,1,2,\dots$.
At stage $t$, in state $i_t$, the players choose actions $\alpha_t\in\actions$ and $\beta_t\in B$ simultaneously and independently.
The stage reward is $\rew_t=\rew(i_t,\alpha_t,\beta_t)$ and the next state is drawn from $\trans(i_t,\alpha_t,\beta_t)$.
The resulting infinite sequence of states and actions is called a play.
A strategy assigns to each finite history of states and actions a distribution over the available actions.
Concurrent games arise in the semantics of temporal logics~\cite{AHK2002} and model the synchronous interaction of components in reactive systems~\cite{AHM2000,AHM2001}.

\mypar{Objectives and values}
An objective specifies the payoff of each play. We consider zero-sum games, where Max aims to maximise the expected payoff and Min aims to minimise it.
Shapley~\cite{S1953} introduced these games with a positive stopping probability in every stage, or equivalently, with discounted rewards.
For $0<\lambda<1$, the $\lambda$-\emph{discounted} payoff is $\sum_{t\ge0}\lambda(1-\lambda)^t\rew_t$; equivalently, the game stops with probability $\lambda$ in every stage and then pays the current reward.
Everett~\cite{E1957} and Gillette~\cite{G1957} considered variants that go on forever, which include reachability and limit-average objectives.
For \emph{limit average} (or \emph{mean payoff}), the payoff is the lower limit of the averages of the rewards along the play, $\liminf_{m\to\infty}\frac1m\sum_{t<m}\rew_t$.
For \emph{reachability}, the payoff is $1$ if some state in a given set of targets is visited, and $0$ otherwise.
This is a special case of limit average: make all targets absorbing with reward $1$ and set all other rewards to $0$; under the natural coupling of plays the two payoffs are equal.
For \emph{parity}, Max wins if the least priority seen infinitely often is even.

The value at a state is the supremum of the expected payoffs that Max can guarantee from that state against all strategies of Min.
Discounted, limit-average and reachability games have a value at every state~\cite{S1953,E1957,MN1981}; we write $v\in[0,1]^n$ for the vector of values, and $v^\lambda$ for $\lambda$-discounted payoffs.
Mertens and Neyman~\cite{MN1981} showed that limit-average games have a value and that it is the limit of the discounted values as the stopping probability tends to zero.
For more on the mathematical properties of these games see~\cite{FV2012,M1998}.

\mypar{Previous results on computing game values}
The complexity of solving concurrent games has been studied for reachability~\cite{AHK1998,EY2008,HKM2009,FMB2013} and limit-average objectives~\cite{CMH2008,HKLMT2011,O2021,BIT2024}.
For $\omega$-regular objectives, the results cover both qualitative and quantitative analysis~\cite{AH2000,AM2001,CAH2006,ACSS2024}.

Values can be irrational. In the \emph{value-approximation} problem we ask for an approximation at every state within a prescribed additive error.
A natural approach is to guess and verify good strategies, but already for reachability objectives
these may require doubly-exponentially small probabilities~\cite{HKM2009}, and value and strategy iteration can take doubly-exponential time~\cite{HIM2014}.
Frederiksen and Miltersen~\cite{FMB2013} showed how to guess strategies in floating-point notation and
approximate the values of concurrent reachability games in $\TFNP^{\NP}$.
This was extended to limit-average objectives in~\cite{BIT2024},
and recently improved to \TFNP\ by Asadi and Chatterjee~\cite{AC2026}.

\mypar{Our contributions}
We give a deterministic algorithm for approximating game values, as follows.

\begin{theorem}[Value approximation]
\label{thm:main}
There is a deterministic polynomial-time algorithm for the following problem.
Given a concurrent game with rational transition probabilities and rewards in $[0,1]$, written in binary,
and a number $a\in\N$ in unary, compute for every state a dyadic rational that differs by at most $2^{-a}$ from the value of
\begin{enumerate}
    \item the discounted game with stopping probability $2^{-M}$, for a given integer $M\ge1$ in binary;
    \item the limit-average game;
    \item the reachability game, for a given set of target states.
\end{enumerate}
\end{theorem}

The theorem is about values only. We make no claim about computing good strategies, nor about
comparing a value exactly with a given threshold, which is \textsf{PosSLP}-hard for limit-average and reachability objectives~\cite{AC2026}.

\mypar{Why this is not immediate}
Even for turn-based stochastic games, where at most one player has a choice at each state, the existence of a polynomial-time algorithm for limit-average objectives was a long-standing open question.
A recent preprint by OpenAI gives a strongly polynomial algorithm for linear programming and settles the turn-based question~\cite[Theorem~11]{OAI2026}.
One of its tools is a search procedure, called \emph{extremal prices} there, that finds an unknown vector from partially reliable signs.
A consequence \cite[Theorem~8]{OAI2026} is that one can approximate the fixed point of a map that contracts the maximum norm by $1-2^{-b}$, in time polynomial in $b$.
As observed in~\cite[Section~9.1]{OAI2026}, Shapley's operator is such a map, so this settles concurrent discounted games with stopping probability $2^{-b}$ if $b$ is given in unary.
Part (1) of \cref{thm:main}, with $M$ in binary, is therefore already new.
For limit-average and reachability games, however, the stopping probabilities that guarantee a good approximation are of the form $2^{-M}$,
where $M$ itself can be exponential in the size of the game.
For the two-action Purgatory games of Hansen, Koucký and Miltersen~\cite{HKM2009} with $2k$ non-terminal states, $k\ge4$, already error $1/4$ requires $M\ge 2^k$ (\cref{app:discount}, using~\cite[Lemma~1 and Corollary~9 of the full version]{HIM2014}).

Three things then go wrong.
\begin{enumerate}
    \item The search looks for the fixed point among the vectors whose coordinates are multiples of a grid size $g$. Since Shapley's operator contracts only by $1-2^{-M}$, a vector with residuals of order $g$ can be $2^Mg$ away from the fixed point, so $g$ must be about $2^{-M}$ times the target precision.

    The search then runs in time polynomial in $M$. Since $M$ can be exponential in the size of the game, we need time polynomial in the bit length $\bit(M)$ instead.
    \item To search in time polynomial in $\bit(M)$ we need short descriptions of the vectors we look for. We use sums of few powers of two. The difficulty is that the vectors must be strict bounds on the value. Their slack in Shapley's equation can be as small as $2^{-M}$, and rounding each coordinate separately can destroy this slack.
    \item The search proposes polynomially many candidate vectors, and for each it needs the signs of the residuals in every state. These signs depend on local matrix games whose entries, such as $(1-2^{-M})$ times a coordinate of the candidate, have about $M$ bits, and solving them by linear programming takes time polynomial in $M$.
\end{enumerate}

We resolve the three issues in turn.
\begin{itemize}
    \item \emph{A sparse search}, for (1).
    We give a version of the search in~\cite{OAI2026} whose running time is polynomial in the number of powers of two needed to write down the unknown vector, and in the \emph{length} of their exponents (\cref{thm:search}).
    We retain the recursion and analysis of~\cite{OAI2026}. What is new is the implementation: experts guess short codes instead of integers, proposals stay sparse, they are computed by small linear programs at decreasing scales, and experts are counted by a finite automaton.
    \item \emph{Short strict bounds}, for (2).
    Like Everett~\cite{E1957}, we enclose the value between vectors that improve strictly, in opposite directions, under the one-step operator.
    We show that there are such vectors close to the discounted values which are sums of polynomially many powers of two (\cref{lem:short-bounds}).
    We round the gaps between consecutive values, as Asadi and Chatterjee~\cite[Lemma~6.10]{AC2026} do for Markov decision processes.
    We apply this idea directly to the concurrent game, without fixing a strategy, and show that the slack survives independent relative errors in every entry of the local matrix games.
    \item \emph{Local signs from small linear programs}, for (3).
    These bounds ensure that the search only needs an approximate sign of each local matrix game.
    We compute it by a second search, over scalings of the columns as in~\cite[Sections~2.1 and~3.2]{OAI2026}. Its queries are short integer vectors, and each is answered by linear programs with short coefficients (\cref{lem:signs}).
    The number of actions is not restricted.
\end{itemize}
That $M$ of polynomial bit length suffices (\cref{lem:discount}) is shown by Oliu-Barton~\cite[Theorem~3]{O2021}, who gives an explicit such $M$ using the determinant method of Attia and Oliu-Barton~\cite{AO2019}. Our algorithm solves the discounted game with such an $M$, which needs to be determined from the input. \Cref{app:discount} reproves the bound with explicit constants.

\mypar{Paper structure}
\Cref{sec:algorithm} states the search theorem and explains why exact signs can mislead and approximate signs can be uncertain; \cref{sec:search} adapts the search of~\cite{OAI2026} to sparse targets.
\Cref{sec:bounds,sec:signs} contain the two new arguments about games: short strict bounds and local signs by a column-scaling search. \Cref{sec:main-proof} combines these ingredients and extends the theorem to parity, liminf and limsup objectives (\cref{thm:priority}).
\Cref{app:discount} bounds the necessary discount, \cref{app:search} proves the search theorem, and \cref{app:priority} treats parity, liminf and limsup objectives.

\section{The Algorithm}
\label{sec:algorithm}
We first reduce to discounted games. The following is \cite[Theorem~3]{O2021}; \cref{app:discount} gives an independent proof.
We write $\norm{x}=\max_i\abs{x_i}$ for the maximum norm, and inequalities between vectors or matrices are meant componentwise.

\begin{lemma}
\label{lem:discount}
Given a concurrent game and $a\in\N$ in unary, one can compute in polynomial time an integer $M$, in binary,
such that the limit-average values satisfy $\norm{v^\lambda-v}\le2^{-a}$ for all $0<\lambda\le2^{-M}$.
\end{lemma}

So from now on fix a stopping probability $\lambda=2^{-M}$, where only the length of $M$ is polynomially bounded, and write
\[
    w\eqdef v^\lambda .
\]

\mypar{Matrix games and Shapley's operator}
The value of a matrix $W\in\R^{\actions\x B}$ is
\[
    \val W\eqdef\max_{x\in\dist(\actions)}\min_{\beta\in B}\,(x^\top W)_\beta=\min_{y\in\dist(B)}\max_{\alpha\in\actions}\,(Wy)_\alpha .
\]
It is monotone in $W$ and satisfies $\val(-W^\top)=-\val W$, as well as $\val(sW+c)=s\val W+c$ for all $s\ge0$ and $c\in\R$.

Shapley~\cite{S1953} showed that $v^\lambda$ is the unique fixed point of the operator $\Shap:\R^n\to\R^n$ with
\begin{equation}
\label{eq:shapley}
    \Shap_i(z)\eqdef\val\Bigl[\lambda\,\rew(i,\alpha,\beta)+(1-\lambda)\sum_{j\in\states}\trans(i,\alpha,\beta)(j)\,z_j\Bigr]_{\alpha,\beta}.
\end{equation}
It is monotone and contracts the maximum norm by a factor $1-\lambda$.
It will be convenient to subtract the current entry $z_i$. We call
\begin{equation}
\label{eq:residual}
    \Res(z)\eqdef\Bigl[\lambda\,\rew(i,\alpha,\beta)+(1-\lambda)\sum_{j\in\states}\trans(i,\alpha,\beta)(j)\,z_j-z_i\Bigr]_{\alpha,\beta}
\end{equation}
the \emph{residual matrix} of state $i$ at $z$. So $\val\Res(z)=\Shap_i(z)-z_i$ and $\val\Res(v^\lambda)=0$.

\begin{example}
\label{ex:game}
In state $s$ both players choose one of two actions. If they choose the same action, the game moves to an absorbing state $s_1$ with reward $1$, and otherwise to an absorbing state $s_0$ with reward $0$. The reward in $s$ is $0$, so the $2\x2$ matrix $\Res[s](z)$ has the entries $(1-\lambda)z_{s_1}-z_s$ on the diagonal and $(1-\lambda)z_{s_0}-z_s$ off the diagonal.
\end{example}

\mypar{Strict bounds}
For recursive games, Everett~\cite{E1957} encloses the value between vectors that improve under the one-step operator, in opposite directions, strictly where they are positive, respectively negative: his classes $C_1$ and $C_2$ consist of lower and upper bounds~\cite[Theorem~1]{E1957}, and a vector approximable from both, which he calls \emph{critical}, is the value~\cite[Theorem~2]{E1957}.
Call $\ell\in\R^n$ a \emph{strict lower bound} if $\Shap(\ell)>\ell$ and $u\in\R^n$ a \emph{strict upper bound} if $\Shap(u)<u$, in every coordinate.

\begin{lemma}[Strict bounds]
\label{lem:strict-bounds}
Let $\ell$ be a strict lower bound, $u$ a strict upper bound, and $z\in\R^n$.
\begin{enumerate}
    \item If $\ell_i-z_i=\max_j(\ell_j-z_j)\ge0$ then $\Shap_i(z)>z_i$.
    \item If $z_i-u_i=\max_j(z_j-u_j)\ge0$ then $\Shap_i(z)<z_i$.
\end{enumerate}
In particular, $\ell<w<u$.
\end{lemma}
\begin{proof}
Let $D=\ell_i-z_i\ge0$ be the maximum in (1). Then $z_j\ge\ell_j-D$ for all $j$ and $z_i=\ell_i-D$, so by \cref{eq:residual},
\begin{equation}
\label{eq:deficit}
    \Res(z)\ge\Res(\ell)-(1-\lambda)D+D=\Res(\ell)+\lambda D
\end{equation}
in every entry. Taking values gives $\Shap_i(z)-z_i\ge\Shap_i(\ell)-\ell_i+\lambda D>0$. The proof of (2) is symmetric.
For $z=w$ the conclusions of (1) and (2) are false, so neither maximum is non-negative.
\end{proof}

Without discounting, Everett needs a separate argument to show that his vectors are bounds; here this follows from \cref{eq:deficit}. We demand strictness in all coordinates so that (1) and (2) apply also if the maximum is $0$.

\Cref{lem:strict-bounds} says that the sign of $\Shap_i(z)-z_i$ is informative, but only for \emph{some} coordinates $i$, and we do not know which ones.
The other signs can be misleading.

\begin{example}
\label{ex:matching}
In the game of \cref{ex:game} with $\lambda=1/4$, the discounted values of $s,s_1,s_0$ are $w=(3/8,1,0)$.
At $z=(1/4,1/2,0)$ the first two coordinates are both too small.
Yet $\Shap_s(z)=\frac34\cdot\frac12\cdot\frac12=\frac3{16}<z_s$, which wrongly suggests decreasing $z_s$.
On the other hand, $\Shap_{s_1}(z)=\frac14+\frac34\cdot\frac12=\frac58>z_{s_1}$ is correct, and $s_1$ is the coordinate in which $z$ is furthest below $w$.
\end{example}

\mypar{Sparse integers}
An integer is $(J,K)$-\emph{sparse} if it is a sum of at most $K$ terms $\pm2^c$ with $0\le c\le J$.
We represent it by the list of signs and exponents, and write the exponents in binary.
For example, $2^M-1$ is $(M,2)$-sparse and has a representation of length $O(\bit(M))$, but its binary representation consists of $M$ ones.

Integers represented in this way can be added, multiplied and compared in polynomial time.
The list for a sum is the concatenation of the lists, and the list for a product contains one term for each pair of terms.
To find the sign of an integer, repeatedly cancel two terms $2^c$ and $-2^c$, or replace two equal terms $\pm2^c$ by $\pm2^{c+1}$.
Every step shortens the list. Once all exponents are distinct, the largest one determines the sign.

\mypar{Searching with unreliable signs}
One can find a vector between $\ell$ and $u$ without knowing which signs to trust.
We state this in general because we will use it twice; \cref{eq:consistent} below abstracts the guarantee of \cref{lem:strict-bounds} at a coordinate of maximal deficit.
An unknown \emph{hypothesis} consists of a sign $h\in\{-1,1\}$ and a target $b\in\Z^N$.
We write
\[
    d_i(p)\eqdef h\,(b_i-p_i)
\]
for the \emph{deficit} of $p\in\Z^N$ in coordinate $i$.
So $d_i(p)\le0$ for all $i$ means that $p\ge b$ if $h=1$, and $p\le b$ if $h=-1$.
Let $L:\Z^N\to\{-1,1\}^N$ be a function that assigns a vector of signs to every query.
The hypothesis is \emph{consistent} with $L$ if for all $p\in\Z^N$ and all $i$,
\begin{equation}
\label{eq:consistent}
    d_i(p)=\max_jd_j(p)\ge0\quad\text{implies}\quad L_i(p)=h .
\end{equation}

\begin{theorem}[Sparse search]
\label{thm:search}
There is a deterministic algorithm that, given $N,K\ge1$, $J\ge0$ and query access to a function $L:\Z^N\to\{-1,1\}^N$, returns a vector $p\in\Z^N$ with the following guarantee: $d_i(p)\le0$ for every $i$ and every hypothesis $(h,b)$ that is consistent with $L$ and whose targets $b_i$ are all $(J,K)$-sparse.
The number of queries, the length of the representations of the output and of all queries, and the running time (not counting the time to answer queries) are polynomial in $N$, $K$ and $\bit(J)$.
The algorithm writes each query and output coordinate as a sum of signed powers of two with exponents between $0$ and $J+K+O(\log(NK+2))$.
\end{theorem}

One output works for all consistent hypotheses, with either sign. The algorithm does not learn what they are.
For example, set $L_i(p)=1$ for $p_i\le1$ and $-1$ otherwise.
All $2^N$ hypotheses $(1,b)$ with $b\in\{0,1\}^N$ are consistent, since $d_i(p)\ge0$ implies $p_i\le b_i\le1$.
The upper hypothesis $(-1,(2,\ldots,2))$ is also consistent, since $d_i(p)\ge0$ then implies $p_i\ge2$.
For $J=K=1$ the output must therefore satisfy $1\le p_i\le2$ for every $i$.

For targets $\abs{b_i}\le R_{\mathrm{tar}}$ in ordinary binary notation, this is essentially OpenAI~\cite[Theorem~2]{OAI2026}: their version uses rational queries and time polynomial in $N$ and $\log R_{\mathrm{tar}}$.
This is not enough for us, as already the target $2^J$ is too large.
We explain in \cref{sec:search} what is new in our version, and give the proof in \cref{app:search}.

\mypar{The algorithm}
Fix a grid size $g=2^{-H}$ (chosen in \cref{eq:parameters}) and consider the idealised function $L$ that assigns to $p\in\Z^n$ the signs of $\Shap_i(gp)-gp_i$, with either sign if the difference is $0$.
By \cref{lem:strict-bounds}, if $\ell$ is a strict lower bound and $u$ a strict upper bound, and both are integer multiples of $g$, then the hypotheses $(1,\ell/g)$ and $(-1,u/g)$ are consistent with $L$.
\Cref{thm:search} then gives some $p$ with $\ell\le gp\le u$. The algorithm is as follows; \cref{sec:main-proof} fills in the parameters.
\begin{enumerate}
    \item Compute $M$ by \cref{lem:discount}, unless it is given.
    \item Run the search of \cref{thm:search} once, for $N=n$. Answer each query $p$ by one sign per state $i$, computed from the residual matrix $\Res(gp)$.
    \item Round the result to $O(a)$ bits.
\end{enumerate}
For games with many actions, step~2 uses \cref{thm:search} a second time, over scalings of the columns of one local matrix game (\cref{sec:signs}). Its targets and queries are short integer vectors, and each query is answered by linear programs with short coefficients, so we do not need a strongly polynomial algorithm for linear programming.

It remains to show that there are \emph{sparse} strict bounds close to $w$ (\cref{sec:bounds}), and that the signs for step~2 can be computed in polynomial time (\cref{sec:signs}).
Signs can be unreliable for two separate reasons. Even exact signs point the wrong way at coordinates where \cref{lem:strict-bounds} gives no guarantee, as in \cref{ex:matching}; \cref{thm:search} copes with this.
In addition, for games with many actions we compute signs only approximately, and this must not destroy the guarantee of \cref{lem:strict-bounds}. The following definition is the interface between \cref{sec:bounds,sec:signs}. For the two-action case, read the following arguments with exact signs; the perturbation guarantee is needed only for the general local test.

\mypar{Signs under relative errors}
For a matrix $U$ and $0\le\sigma<1$ let
\[
    U^-\eqdef U-\sigma\abs{U}\qquad\text{and}\qquad U^+\eqdef U+\sigma\abs{U},
\]
where $\abs{U}$ is the entrywise absolute value. These are the smallest and largest matrices that can be obtained from $U$ if every entry is multiplied by its own factor in $[1-\sigma,1+\sigma]$.
For $\mu>0$, a sign $s\in\{-1,1\}$ is \emph{$(\sigma,\mu)$-correct} for $U$ if
\[
    \val U^-\ge\mu\ \text{ implies }\ s=1\qquad\text{and}\qquad \val U^+\le-\mu\ \text{ implies }\ s=-1 .
\]
So both signs are correct if $\val U^-<\mu$ and $\val U^+>-\mu$, in particular if such factors can change the sign of the value.

\section{Searching over Sparse Targets}
\label{sec:search}
We sketch the proof of \cref{thm:search}; the details are in \cref{app:search}. We recall the search of OpenAI~\cite{OAI2026}, and then explain what fails for sparse targets and how we replace it.

\mypar{The recursion of OpenAI}
The algorithm keeps a pool $\mathcal E$ of weighted \emph{experts}, each guessing two target coordinates and optionally a \emph{pivot}: a guessed coordinate used to raise the threshold inherited by a recursive call.
It proposes the lexicographically least minimiser $p$ of the weighted sum of the experts' losses, where the loss is the largest excess of a guessed deficit over the expert's threshold, or $0$; without a pivot the threshold is $0$.
It then calls itself with $p$ appended to a history, queries $L$ at the vector $x$ that this call returns, and rewards each expert according to the signs of $x-p$, using $L(x)$ in coordinates where $x$ and $p$ agree.
First-order optimality of $p$ makes the weighted sum of gains non-positive (\cref{lem:optimality}), which bounds the growth of the total weight, while a true guess earns $1$ if its deficit at $p$ reaches the threshold met by the recursive call (\cref{lem:true-guess}).
Calls return coordinatewise medians. The depth is $D_{\mathrm{rec}}=10\bit(N)+1=O(\log N)$; pivots and the gains returned by recursive calls keep the number of probes per call constant below the root.
The number of queries is then polynomial in $N$ and $\log\card{\mathcal E}$.
This is a variant of the recursion in~\cite[Sections~6.1--6.5]{OAI2026}.

\mypar{What fails for sparse targets}
Section~6.6 of~\cite{OAI2026} lets experts guess integers in $[-R_{\mathrm{tar}},R_{\mathrm{tar}}]$ and runs in time polynomial in $N$ and $\log R_{\mathrm{tar}}$.
For us $\log R_{\mathrm{tar}}$ is about $J$ and can be exponential. We replace three parts of that implementation, computing proposals without listing experts: sparsity bounds their representation, small linear programs find their terms, and the weights these need come from counting code assignments and replaying scores within each layout and cell.

\mypar{Experts guess codes}
An expert guesses \emph{codes}: pairs of bit masks of length $J+K$ with at most $K$ ones each, given by the positions of their ones, whose difference is the guessed target.
Every $(J,K)$-sparse integer has such a code, and there are at most $(J+K+1)^{2K}$ codes.
So $\log\card{\mathcal E}$, and with it the number of queries, is polynomial in $N$, $K$ and $\bit(J)$.

\mypar{Proposals stay sparse}
In~\cite{OAI2026} a proposal is a vertex of a polyhedron, and following the ties between the guesses of single experts bounds its coordinates in magnitude.
The same argument expresses each proposal coordinate as a sum of at most $4KN(D_{\mathrm{rec}}+1)$ signed powers of two with exponents at most $J+K$ (\cref{lem:sparsity}).
So all queries have short representations, although their binary expansions can be exponentially long.

\mypar{Computing proposals with short binary numbers}
The ellipsoid method used in~\cite{OAI2026} to find a proposal would have to handle numbers with about $J$ bits.
Instead we use that the objective is a weighted sum of maxima of affine functions whose slopes lie in $\{0,\pm e_1,\ldots,\pm e_N\}$, where $e_i$ is the $i$th unit vector.
Perturbing each intercept by at most $\delta_{\mathrm{LP}}$ moves the lexicographically least minimiser by at most $4N\delta_{\mathrm{LP}}$; \cref{lem:stability} gives the corresponding statement for minimisation on a box.
On a box of radius $R'$ we can round intercepts to multiples of $\delta_{\mathrm{LP}}$, polynomially smaller than $R'$, and solve a linear program of polynomial size (\cref{lem:local}).
We find the proposal from the coarsest scale downwards: a bisection over the radius finds the scale of the largest unknown term, and every round fixes at least one new term of the proposal (\cref{lem:recover}). By sparsity there are polynomially many rounds.

\mypar{Counting experts with automata}
The linear programs need the total weight of each \emph{type} of experts, which records the slopes and the rounded, capped losses of all options relative to their maximum at the box centre.
In~\cite{OAI2026} the experts in a cell correspond to the integer points of a box cut by constraints on differences of guesses, and they are counted by summing polynomials.
Our experts are tuples of codes, and a cell consists of the tuples whose values satisfy a few linear inequalities with sparse right-hand sides.
We count them with a finite automaton that reads all masks simultaneously, digit by digit, keeping track of carries and of the number of ones (\cref{lem:automaton}).
Its number of states does not depend on $J$. The masks are long, but long stretches without digits of a right-hand side are processed by polynomially many vector updates, independently of their length, by an identity for powers of the transition matrix (\cref{lem:jump}).

\section{Short Strict Bounds}
\label{sec:bounds}
Recall that $w$ is the vector of $\lambda$-discounted values and $\lambda=2^{-M}$.
Fix the target accuracy $2^{-a}$ and put $\delta=2^{-(a+3)}$. Our task is to prove the existence of two vectors $\ell,u$ with three properties.
\begin{enumerate}
    \item \emph{Closeness.} We need $\ell\le w\le u$, with every vector between the bounds within $3\delta$ of $w$ in maximum norm.
    \item \emph{Strict inequalities.} We need $\Shap(\ell)>\ell$ and $\Shap(u)<u$. For many actions we also need enough margin for the relative errors of the sign test at every maximal non-negative deficit.
    \item \emph{Sparsity.} On a common grid of spacing $g$, the vectors $\ell/g$ and $u/g$ must have short representations as sums of signed powers of two.
\end{enumerate}
The algorithm never computes either bound. We can therefore use $w$ to construct them in the proof.
What the algorithm must compute from $n,a,M$ is the grid spacing, the sparsity bounds and the accuracy required of the sign test.

\mypar{Parameters}
Write $\one$ for the all-ones vector. We use
\begin{equation}
\label{eq:parameters}
\begin{gathered}
    \delta=2^{-(a+3)},\qquad {\hat n}=n+1,\qquad k=a+\bit({\hat n})+9,\qquad \sigma=2^{-k},\\
    H=M+k,\qquad g=2^{-H}=\lambda\sigma,\qquad J=H+k,\qquad K={\hat n}k+2,\qquad \mu=\lambda\delta/2 .
\end{gathered}
\end{equation}
Here $\delta$ is the precision we aim for, $k$ is the number of binary digits kept per gap, and $g$ is the grid on which we search.
After adjoining $0$ and $1$, there are at most $\hat n$ gaps between consecutive values. The sign test tolerates a relative error $\sigma$ in each entry of a local matrix game and must detect a margin of $\mu$. We pass $J,K$ to \cref{thm:search}.
All of these can be computed without knowing $w$. The parameters $k$ and $K$ are polynomial in $n$ and $a$, and do not depend on $M$, and ${\hat n}<2^{\bit({\hat n})}$ implies
\begin{equation}
\label{eq:small-sigma}
    {\hat n}\sigma<\delta/64\qquad\text{and}\qquad {\hat n}g<\lambda\delta/64 .
\end{equation}

\begin{lemma}[Short strict bounds]
\label{lem:short-bounds}
There are $\ell,u\in\R^n$ with $w-3\delta\one\le\ell\le w\le u\le w+3\delta\one$ such that all entries of $\ell/g$ and $u/g$ are $(J,K)$-sparse integers, and for all $z\in\R^n$,
\begin{enumerate}
    \item if $\ell_i-z_i=\max_j(\ell_j-z_j)\ge0$ then $\val\Res(z)^-\ge\mu$;
    \item if $z_i-u_i=\max_j(z_j-u_j)\ge0$ then $\val\Res(z)^+\le-\mu$.
\end{enumerate}
\end{lemma}

Taking $z=\ell$ in (1) and $z=u$ in (2) gives strict bounds, since $\val\Res(z)^-\le\val\Res(z)\le\val\Res(z)^+$. In addition, they are sparse, and the signs remain informative under relative errors of size $\sigma$ in every entry.

Strict bounds need not be sparse. For instance, $\Shap(w-\delta\one)\ge w-\delta\one+\lambda\delta\one$.
But the slack is only $\lambda\delta$, so rounding each coordinate independently would require a precision of about $M$ bits.
Instead, we round the \emph{gaps} between consecutive values, and scale them so that larger values have larger slopes.
A convex transformation of the values of this kind is used by Asadi and Chatterjee~\cite[Lemma~6.10]{AC2026} for Markov decision processes.
With an optimal strategy of Max fixed, their lemma gives sparse $\ell$ with $\Shap(\ell)\ge\ell$; our slopes above one add the margin $\mu$ and tolerance $\sigma$.

\mypar{Rounding the gaps}
Let $0=x_0<x_1<\dots<x_q=1$ be the distinct elements of $\{0,1,w_1,\ldots,w_n\}$, so $q\le {\hat n}$.
We want to choose \emph{one} slope at $x_j$ that works for every possible successor of a state with value $x_j$. This includes successors on both sides of $x_j$.
To the right we need a lower bound on the rise per unit distance. To the left we subtract rises, so we need an upper bound.
We can meet both requirements by assigning increasing slopes to the listed values and using the average of the two endpoint slopes on each gap.

For $0\le j\le q$ set $s(x_j)=1+(j+\tfrac12)\delta/\hat n$. On the gap of length $\eta_j=x_{j+1}-x_j$ the desired rise is
\[
    t_j\eqdef\frac{s(x_j)+s(x_{j+1})}{2}\,\eta_j
        =\Bigl(1+(j+1)\frac{\delta}{\hat n}\Bigr)\eta_j .
\]
For instance, in \cref{ex:matching} the values are $0,3/8,1$ and $\hat n=4$. At the middle value,
\[
     \underbrace{1+\delta/4}_{t_0/\eta_0}
     \ <\ \underbrace{1+3\delta/8}_{s(3/8)}
     \ <\ \underbrace{1+\delta/2}_{t_1/\eta_1}.
\]
The slope at $3/8$ leaves room for rounding on \emph{both} gaps.

\mypar{How much rounding the gap permits}
On every gap the available margin on either side of $t_j$ is $\delta\eta_j/(2\hat n)$.
Let $\rho_j$ be $t_j$ rounded down to its $k$ most significant binary digits. If $2^e\le t_j<2^{e+1}$, the last retained place is $2^{e-k+1}\le2\sigma t_j$.
Since $t_j\le2\eta_j$, rounding costs at most $4\sigma\eta_j$.
Multiplying $\rho_j$ by any $c\in[1-\sigma,1+\sigma]$ costs at most another $2\sigma\eta_j$.
By \cref{eq:small-sigma} the combined error fits within the margin.
\[
    \abs{c\rho_j-t_j}\le 6\sigma\eta_j
       \le \frac{\delta}{2\hat n}\eta_j
    \quad\Longrightarrow\quad
    s(x_j)\eta_j\le c\rho_j\le s(x_{j+1})\eta_j .
\]

It remains to put every rise on the same grid. Remove all powers smaller than $g$ from $\rho_j$ to obtain $\rho'_j$. This loses less than $g$ per gap, even if the entire rise disappears. Define
\[
    Y(x_j)\eqdef-2\delta+\sum_{m<j}\rho'_m .
\]
We now sum the inequalities for the individual gaps to compare any two listed values.

\begin{lemma}
\label{lem:slopes}
For all $x,y\in\{x_0,\ldots,x_q\}$ and every $c\in[1-\sigma,1+\sigma]$,
\begin{equation}
\label{eq:slope}
    c\,\bigl(Y(y)-Y(x)\bigr)\ge s(x)\,(y-x)-2{\hat n}g .
\end{equation}
Moreover, $x-3\delta\le Y(x)\le x-\delta$.
\end{lemma}
\begin{proof}
First use the rises $\rho_j$ before removing powers below $g$.
If $y>x$, each gap from $x$ to $y$ contributes $c\rho_j\ge s(x_j)\eta_j\ge s(x)\eta_j$.
If $y<x$, we subtract the rises from $y$ to $x$, and on each such gap $c\rho_j\le s(x_{j+1})\eta_j\le s(x)\eta_j$.
In either direction the sum is at least $s(x)(y-x)$. Replacing $\rho_j$ by $\rho'_j$ changes it by at most $2\hat n g$, since $c\le2$ and there are at most $\hat n$ gaps. This proves \cref{eq:slope}.

Taking $c=1$ gives $\eta_j\le\rho_j\le t_j\le(1+\delta)\eta_j$.
The gaps from $0$ to $x$ have total length $x$, so using $\hat n g\le\delta$ we obtain
\[
    x-3\delta\le -2\delta+x-\hat n g\le Y(x)\le -2\delta+(1+\delta)x\le x-\delta .\qedhere
\]
\end{proof}

In \cref{lem:slopes}, $s(x)$ depends neither on $y$ nor on $c$.
We let $\ell_i=Y(w_i)$.
By \cref{eq:slope}, moving to a successor changes $\ell$ by at least $s(w_i)$ times the change of $w$, up to the grid error $2\hat ng$.
The margin comes from stopping: it gains an extra $\delta$ with probability $\lambda$, since $Y$ lies at least $\delta$ below the identity.

\begin{proof}[Proof of \cref{lem:short-bounds}]
We first show that for every state $i$,
\begin{equation}
\label{eq:robust}
    \Res(\ell)^-\ge s(w_i)\,\Res(w)+\mu .
\end{equation}
Every entry of $\Res(\ell)^-$ is the corresponding entry of $\Res(\ell)$ multiplied by some $c\in[1-\sigma,1+\sigma]$, so it suffices to show that for every such $c$, $c$ times each entry of $\Res(\ell)$ is at least $s(w_i)$ times the corresponding entry of $\Res(w)$ plus $\mu$.
Fix an entry $(\alpha,\beta)$ and $c\in[1-\sigma,1+\sigma]$, and let $x=w_i$.
By definition, the entry of $\Res(\ell)$ is the expectation of $X-\ell_i$,
where $X$ is $\ell_j$ if the game continues in state $j$, and if the game stops then $X$ is either $1$ or $0$, with expectation $\rew(i,\alpha,\beta)$.
If the game continues in $j$ then \cref{eq:slope} gives
\[
    c\,(\ell_j-\ell_i)\ge s(x)(w_j-x)-2{\hat n}g .
\]
If the game stops with payoff $\theta\in\{0,1\}$ then $\theta-Y(\theta)\ge\delta$ by \cref{lem:slopes} and so
\[
    c\,(\theta-\ell_i)=c\,\bigl(Y(\theta)-Y(x)\bigr)+c\,\bigl(\theta-Y(\theta)\bigr)\ge s(x)(\theta-x)-2{\hat n}g+(1-\sigma)\delta .
\]
The game stops with probability $\lambda$. Taking expectations, $c$ times the entry of $\Res(\ell)$ is at least $s(x)$ times the entry of $\Res(w)$ plus
$\lambda(1-\sigma)\delta-2{\hat n}g\ge\lambda\delta/2=\mu$, by \cref{eq:small-sigma}.
This shows \cref{eq:robust}, as $c$ is arbitrary.

Now let $z$ be as in (1) and $D=\ell_i-z_i\ge0$. Then $\Res(z)\ge\Res(\ell)+\lambda D\ge\Res(\ell)$ as in \cref{eq:deficit}.
The function $x\mapsto x-\sigma\abs{x}$ is increasing, so $\Res(z)^-\ge\Res(\ell)^-$, and because $\val\Res(w)=0$ we get
\[
    \val\Res(z)^-\ge\val\Res(\ell)^-\ge s(w_i)\val\Res(w)+\mu=\mu .
\]

To get $u$, exchange the players and replace every reward $r$ by $1-r$. The resulting game has discounted values $\one-w$ and its residual matrix at $\one-z$ is $-\Res(z)^\top$.
Let $\bar\ell$ be the vector constructed above for this game and $u=\one-\bar\ell$.
If $z_i-u_i=\bar\ell_i-(1-z_i)$ is maximal and non-negative, then (1) for this game says that $\val(-\Res(z)^\top)^-\ge\mu$. Since $(-\Res(z)^\top)^-=-(\Res(z)^+)^\top$, this means $\val\Res(z)^+\le-\mu$.

The bounds on $\ell$ and $u$ follow from \cref{lem:slopes}.
For the sparsity, let $w_i=x_{j_i}$, and write $\bar\rho'_m$ for the rounded gaps of the reflected game, in which $1-w_i$ has index $q-j_i$. Then
\[
    \ell_i/g=-2^{H-a-2}+\sum_{m<j_i}\rho'_m/g
    \qquad\text{and}\qquad
    u_i/g=2^H+2^{H-a-2}-\sum_{m<q-j_i}\bar\rho'_m/g .
\]
Each $\rho'_m$ and $\bar\rho'_m$ is a sum of at most $k$ distinct powers of two, all between $g$ and $2$, so these consist of at most ${\hat n}k+2=K$ signed powers of two, with exponents between $0$ and $H+1\le J$.
\end{proof}

\section{Signs of Matrix Games with Sparse Integer Entries}
\label{sec:signs}
We have shown which signs the state search needs. To compute one such sign, we scale the residual matrix by a positive factor that clears denominators and makes the required margin at least one (\cref{sec:main-proof}).
We can therefore work with an integer matrix $W$ whose entries are given as short sums of signed powers of two. Write $n_{\mathrm{row}}$ for the number of rows and $q$ for the number of columns.

\begin{lemma}[Local signs]
\label{lem:signs}
Given $W$, where each entry is represented by a list of signed powers of two, and $k\ge1$ in unary, one can compute in polynomial time a sign that is $(\sigma,1)$-correct for $W$, where $\sigma=2^{-k}$.
\end{lemma}

\mypar{Warm-up: two actions}
If both players have two actions, an exact sign can be computed by sparse arithmetic alone, and then $\sigma$ plays no role.
If some row of $W$ has only non-negative entries then $\val W\ge0$, and if some column has only negative entries then $\val W<0$.
Otherwise each row and column has exactly one negative entry, so after permuting them
\[
    W=\begin{pmatrix}a&-b\\-c&d\end{pmatrix}\qquad\text{with }a,d\ge0\text{ and }b,c>0 .
\]
Max guarantees $0$ with the first row played with probability $\pi$ if and only if $c/(a+c)\le\pi\le d/(b+d)$, so $\val W\ge0$ if and only if $ad\ge bc$.
Sparse integer products and comparisons take polynomial time (\cref{sec:algorithm}), so returning $1$ if $\val W\ge0$ and $-1$ otherwise is $(0,1)$-correct.
At the query of \cref{ex:matching}, $8\Res[s](z)=\bigl(\begin{smallmatrix}1&-2\\-2&1\end{smallmatrix}\bigr)$, so the test compares $ad=1$ with $bc=4$ and returns the negative sign observed there.

\mypar{Conclusion for two actions}
Duplicate an action if a player has only one.
For a query $p$ of the state search, apply the product test in each state to
$W=N_0\,2^{M+H}\Res(gp)$. This positive factor clears all denominators.
The entries have short lists of signed powers of two. Indeed, the cleared probabilities and rewards have polynomial binary length, and multiplying by $2^M$ or $2^H$ just shifts exponents (see \cref{eq:scaled}).
Thus every query can be answered in polynomial time, even if the transitions are random and the rewards depend on both actions.

By \cref{lem:short-bounds} the two hypotheses with targets $\ell/g$ and $u/g$ are consistent with the exact signs.
Hence \cref{thm:search} returns $p$ with $\ell\le gp\le u$ in polynomial time.
Clipping $gp$ to $[0,1]^n$ and rounding down to multiples of $\delta$ costs at most another $\delta$ in error, for a total of $4\delta=2^{-(a+1)}$. Each rounded entry is found by $O(a+1)$ sparse comparisons.
For limit average and reachability the other half of the error allowance pays for discounting by \cref{lem:discount} at precision $a+1$.
This proves \cref{thm:main} for two actions.

\mypar{Many actions}
For any fixed number of actions, we can compare determinants of square submatrices, but their number grows exponentially with the number of actions.
Linear programming can find the sign of $\val W$, but the entries of $W$ can have exponentially many bits.
If we normalise and round the entries to short numbers, we may lose the information that determines the sign.

\begin{example}
\label{ex:scales}
For $\kappa\in\{1,4\}$ and a power of two $C\ge4$ consider
\[
    W_\kappa=16\begin{pmatrix} C&-\kappa\\-C/2&1\end{pmatrix} .
\]
For $\sigma\le1/16$ the row and column distributions $x=(3,4)^\top/7$ and $y=(3,C)^\top/(C+3)$ give
\[
    x^\top W_1^-\ge \tfrac17(11C,9)>\one^\top,\qquad
    W_4^+y\le-\frac{C}{2(C+3)}(18,11)^\top<-\one .
\]
Thus even a $(\sigma,1)$-correct test must distinguish the two matrices. Yet row normalisation gives $(1,-\kappa/C)$ and $(-1,2/C)$, so rounding upwards at any fixed precision makes the matrices identical for large $C$.
Dividing the first column by $C$ before normalising gives distinct first rows $(1,-1)$ and $(1/4,-1)$.
\end{example}

The right scale for each column depends on an unknown optimal strategy.
We use the search from \cref{thm:search} with one coordinate per column: a query $p\in\Z^q$ multiplies column $j$ by $2^{-p_j}$.
This is the labelling scheme of OpenAI~\cite[Sections~2.1, 3.1, 3.2]{OAI2026}, and \cref{ex:scales} mirrors their Figure~1. New here is the use for matrix games with sparse integer entries, where $(\sigma,1)$-correctness lets row normalisation and rounding to $O(k+\log(n_{\mathrm{row}}q))$ bits replace their calibration and compression~\cite[Sections~4, 5]{OAI2026}.

\mypar{Answering a query}
Given $p\in\Z^q$, let $t_j=2^{-p_j}$ and for each row $i$ let $m_i=\max_j\abs{W_{ij}}t_j$. Let
\[
    \widetilde W_{ij}\eqdef\frac{W_{ij}\,t_j}{m_i}\in[-1,1],\qquad Q_{\mathrm{round}}\eqdef8n_{\mathrm{row}}q2^k,\qquad \widehat W_{ij}\eqdef\lceil Q_{\mathrm{round}}\widetilde W_{ij}\rceil ,
\]
where rows with $m_i=0$ stay zero.
For every column $j$, return $L_j(p)=1$ if the linear program
\begin{equation}
\label{eq:lp}
    \text{find }\xi\in[0,1]^{n_{\mathrm{row}}}\text{ with }\widehat W^\top \xi\ge4n_{\mathrm{row}}q\,e_j
\end{equation}
is feasible, where $e_j$ is the $j$th unit vector, and $L_j(p)=-1$ otherwise.
Thus the same test asks for a non-negative payoff in every column and an extra margin in column $j$.
The upper bound $\xi_i\le1$ limits how much rounding can contribute to this margin. Each column can use its own $\xi$.

\mypar{The algorithm}
Let $E_{\max}\ge0$ be least with $\abs{W_{ij}}\le2^{E_{\max}}$ for all $i,j$, and put $R_{\mathrm{tar}}=E_{\max}+\bit(q)+1$.
Run the algorithm of \cref{thm:search} with $N=q$, $J=K=\bit(R_{\mathrm{tar}})$ and $L$. For its output $p$, return $1$ if $p_1>0$ and $-1$ otherwise.

\begin{proof}[Proof of \cref{lem:signs}]
We construct a consistent hypothesis in each case in which a sign is required.
\begin{enumerate}
    \item If $\val W^-\ge1$ then $L$ is consistent with a hypothesis $(1,b)$ with $1\le b_j\le R_{\mathrm{tar}}$ for all $j$.
    \item If $\val W^+\le-1$ then $L$ is consistent with a hypothesis $(-1,-b)$ with $1\le b_j\le R_{\mathrm{tar}}$ for all $j$.
\end{enumerate}
Each target has at most $\bit(R_{\mathrm{tar}})$ bits, so is $(\bit(R_{\mathrm{tar}}),\bit(R_{\mathrm{tar}}))$-sparse.
By \cref{thm:search}, the output satisfies $p_j\ge b_j\ge1$ for all $j$ in case (1) and $p_j\le-b_j\le-1$ for all $j$ in case (2), so already $p_1$ has the correct sign.

In both cases, we will define weights $\omega_j$ with $1\le\omega_j\le q2^{E_{\max}}+1$ for the columns and let $b_j=1+\lfloor\log_2\omega_j\rfloor$.
So $2^{b_j-1}\le\omega_j<2^{b_j}$, and $1\le b_j\le R_{\mathrm{tar}}$ because $q2^{E_{\max}}+1\le2^{E_{\max}+\bit(q)}$.
Let $h=1$ in case (1) and $h=-1$ in case (2). The deficits are $b_j-hp_j$.
If $j$ maximises $b_j-hp_j$ then for every column $m$,
\begin{equation}
\label{eq:dominant}
    \omega_m2^{-hp_m}\le2^{b_m-hp_m}\le2^{b_j-hp_j}\le2\,\omega_j2^{-hp_j} .
\end{equation}
Thus the scaled weight of a maximising column is at least half the largest scaled weight. We use this fact twice. For Max we must cancel the row divisors to build a feasible $\xi$. For Min we must cancel the column multipliers to rule out every such $\xi$. These witnesses are needed only in the proof, so we may use optimal strategies that the algorithm never computes.

\emph{Case (1). A feasible vector from Max.}
Choose a row distribution $x^*$ with $(x^*)^\top W^-\ge\one$.
For each column $m$ let $\omega_m=\sum_i x_i^*\abs{W_{im}}$. The guarantee in $W^-$ gives
\[
       2^{E_{\max}}\ge\omega_m\ge \sum_i x_i^*W_{im}
                              \ge 1+\sigma\omega_m .
\]
The weights therefore have the required range. To undo the row normalisation we multiply $x_i^*$ by $m_i$. For a maximiser $j$ of $b_j-p_j$, \cref{eq:dominant} gives
\[
       x_i^*m_i=\max_m x_i^*\abs{W_{im}}t_m
               \le\max_m\omega_mt_m\le2\omega_jt_j .
\]
Thus $\xi_i=x_i^*m_i/(2\omega_jt_j)$ lies in $[0,1]$. Cancelling the row divisors gives
\[
      (\widetilde W^\top\xi)_m
       =\frac{t_m\sum_i x_i^* W_{im}}{2\omega_jt_j}
       \ge\frac{\sigma\omega_mt_m}{2\omega_jt_j}.
\]
All coordinates are non-negative and coordinate $j$ is at least $\sigma/2$. Since $Q_{\mathrm{round}}\sigma/2=4n_{\mathrm{row}}q$ and we round upwards, $\xi$ passes \cref{eq:lp}.

\emph{Case (2). A contradiction from Min.}
Choose a column distribution $y^*$ with $W^+y^*\le-\one$, hence $Wy^*\le-\one$.
We need strictly positive weights even on columns unused by $y^*$.
Adding one to every weight can increase any row payoff by at most $q2^{E_{\max}}$, so we first multiply $y^*$ by this amount. Then
\[
       \omega=q2^{E_{\max}}y^*+\one,\qquad
       W\omega\le-q2^{E_{\max}}\one+W\one\le0 .
\]
These weights also have the required range.
This time we undo the column scaling by putting $\nu_{\mathrm{col},m}=\omega_m/t_m$.
For a maximiser $j$ of $b_j+p_j$, \cref{eq:dominant} gives
$\sum_m \nu_{\mathrm{col},m}\le2q\nu_{\mathrm{col},j}$.
In every non-zero row, $(\widetilde W\nu_{\mathrm{col}})_i=(W\omega)_i/m_i\le0$, and zero rows stay zero.

If $\xi$ passed \cref{eq:lp}, weighting the column inequalities by $\nu_{\mathrm{col}}$ would give
\[
\begin{aligned}
   4n_{\mathrm{row}}q\,\nu_{\mathrm{col},j}
       &\le \xi^\top\widehat W\nu_{\mathrm{col}}\\
       &\le Q_{\mathrm{round}}\xi^\top\widetilde W\nu_{\mathrm{col}}
           +\Bigl(\sum_i\xi_i\Bigr)\Bigl(\sum_m\nu_{\mathrm{col},m}\Bigr)
        \le 2n_{\mathrm{row}}q\,\nu_{\mathrm{col},j}.
\end{aligned}
\]
The second line uses that rounding adds less than one per entry and $\xi_i\le1$.
This contradicts $\nu_{\mathrm{col},j}>0$.
Thus in both cases every maximising column, including every tie, receives the required sign.

\emph{Bit cost.}
If each entry of $W$ has at most $B$ terms with exponents at most $e$, its magnitude is at most $B2^e\le2^{e+\bit(B)}$.
We can therefore find $E_{\max}$ by bisection on $[0,e+\bit(B)]$ using sparse comparisons.
Thus $\bit(E_{\max})$ and $J=K=\bit(R_{\mathrm{tar}})$ are polynomial in the input length.
By \cref{thm:search} each $p_j$ is a sum of polynomially many signed powers with polynomially bounded exponents, so we can write $p_j$ itself in ordinary binary.

To multiply column $j$ by $t_j$, subtract $p_j$ from its exponents. Add the same shift to all columns to make every exponent non-negative. This leaves $\widetilde W$ unchanged.
Find the row maxima $m_i$ by sparse comparisons, leaving zero rows unchanged.
In a non-zero row, find $\widehat W_{ij}$ by binary search for the least integer $f\in[-Q_{\mathrm{round}},Q_{\mathrm{round}}]$ with $Q_{\mathrm{round}}W_{ij}t_j\le f m_i$. The common shift cancels from this comparison.
Each query thus uses polynomially many sparse operations and $q$ linear programs with $O(k+\log(n_{\mathrm{row}}q))$-bit coefficients.
\end{proof}

\section{Proof of the Main Theorem}
\label{sec:main-proof}
To prove \cref{thm:main}, it suffices to consider parts (1) and (2): reachability is a special case of limit-average.

\mypar{The algorithm}
Let $\delta=2^{-(a+3)}$. For limit-average games, apply \cref{lem:discount} with $a+1$ in place of $a$ to compute $M$ such that $\norm{v^\lambda-v}\le2^{-(a+1)}=4\delta$ for $\lambda=2^{-M}$. For discounted games, $M$ is given.
With $k,H,J,K,g$ as in \cref{eq:parameters}, run the algorithm of \cref{thm:search} for $N=n$ and the given $J,K$.

To answer a query $p\in\Z^n$, consider for each state $i$ the matrix $W=N_02^{M+H}\Res(gp)$, where $N_0$ is the common denominator of probabilities and rewards.
By \cref{eq:residual}, its entries are the integers
\begin{equation}
\label{eq:scaled}
    2^H\,N_0\rew(i,\alpha,\beta)+(2^M-1)\sum_{j\in\states}N_0\trans(i,\alpha,\beta)(j)\,p_j-2^MN_0\,p_i .
\end{equation}
Use \cref{lem:signs} on $W$ and $k$ to obtain $L_i(p)$. For the final output $p$ of the search, clip each $gp_i$ to $[0,1]$ and round down to a multiple of $\delta$.

\mypar{Correctness}
For every matrix $U$ and $c>0$ we have $(cU)^-=cU^-$ and $(cU)^+=cU^+$. So $L_i(p)$ is $(\sigma,1)$-correct for $W$, and therefore $(\sigma,\mu)$-correct for $\Res(gp)$, as
\[
    N_02^{M+H}\mu=N_02^{M+H}\cdot2^{-M}\cdot2^{-(a+4)}=N_02^{H-a-4}\ge1 .
\]
By \cref{lem:short-bounds}(1), $\ell_i-gp_i=\max_j(\ell_j-gp_j)\ge0$ implies $L_i(p)=1$.
Thus $(1,\ell/g)$ is consistent with $L$, and so is $(-1,u/g)$ by part (2).
The targets are $(J,K)$-sparse, so \cref{thm:search} gives $\ell\le gp\le u$ and $\norm{gp-v^\lambda}\le3\delta$.
Projection to $[0,1]$ does not increase this distance because $v^\lambda\in[0,1]^n$, and rounding adds at most $\delta$.
For limit-average games, discounting adds $4\delta$, so the total error is at most
\[
    3\delta+\delta+4\delta=8\delta=2^{-a}.
\]
In \cref{ex:matching}, the search need not find $w$ or either bound; it returns some vector between $\ell$ and $u$.

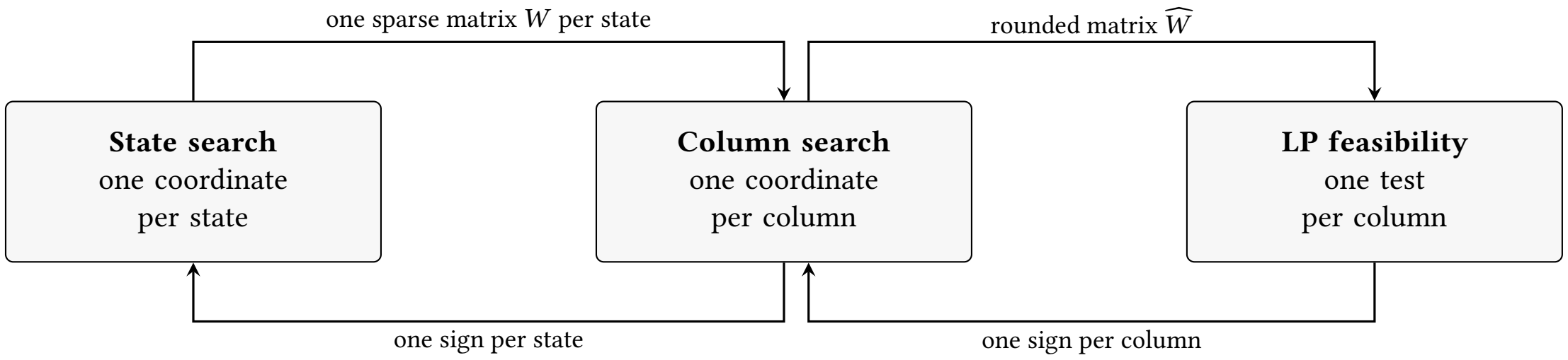
\begin{figure}[ht]
\centering
\begin{tikzpicture}[
  every node/.style={font=\small,align=center},
  stage/.style={draw,rounded corners=2pt,fill=black!3,minimum height=15mm,
                text width=.218\linewidth,inner sep=3pt},
  flow/.style={->,>=stealth,semithick},
  msg/.style={font=\footnotesize,inner sep=2pt}]
\node[stage] (outer) at (0,0) {\textbf{State search}\\one coordinate\\per state};
\node[stage] (inner) at (.365\linewidth,0) {\textbf{Column search}\\one coordinate\\per column};
\node[stage] (lp) at (.730\linewidth,0) {\textbf{LP feasibility}\\one test\\per column};
\draw[flow] (outer.north) -- ++(0,.55) -| node[pos=.25,above,msg]{one sparse matrix $W$ per state} (inner.north);
\draw[flow] (inner.north) ++(.23,0) -- ++(0,.55) -| node[pos=.25,above,msg]{rounded matrix $\widehat W$} (lp.north);
\draw[flow] (lp.south) -- ++(0,-.55) -| node[pos=.25,below,msg]{one sign per column} ([xshift=.23cm]inner.south);
\draw[flow] (inner.south) -- ++(0,-.55) -| node[pos=.25,below,msg]{one sign per state} (outer.south);
\end{tikzpicture}
\caption{Answering a state query for arbitrary action sets. For two actions the product comparison replaces the last two boxes.}
\Description{The state search sends a sparse residual matrix for each state to a column search. Each column query gives a rounded matrix for linear programming. The tests return one sign per column, and the column search returns one sign for the state.}
\label{fig:two-searches}
\end{figure}

\mypar{Running time}
Each state query calls one column search per state (\cref{fig:two-searches}).

\emph{State queries.}
The parameters $k,K$ are polynomial in $n,a$, and $M,H,J$ have polynomial binary length.
Each $p_i$ has a short list of signed powers by \cref{thm:search}. So does every entry of $W$ in \cref{eq:scaled}, since the cleared data have polynomial binary length and $2^M,2^H$ only shift exponents.

\emph{Column queries.}
Here $p_j$ is itself an exponent. Since $J=K=\bit(R_{\mathrm{tar}})$ is polynomial in the description length of $W$, the exponent bound in \cref{thm:search} lets us write $p_j$ in ordinary binary and shift column $j$ without expanding $2^{-p_j}$.

\emph{Linear programs and output.}
With $P$ state queries and at most $P'$ queries per column search, we solve at most $PnP'q$ LPs with $O(k+\log(n_{\mathrm{row}}q))$-bit coefficients (\cref{lem:signs}).
Each LP takes polynomial time, as do both searches apart from their oracles (\cref{thm:search}).
Rounding by bisection takes $O(a+1)$ sparse comparisons per state. \qed

\mypar{Other objectives}
State-dependent stopping reduces to a uniform discount: state $i$ moves with probability $\nu_i=2^{-M_i}$ to an absorbing copy paying its reward. With uniform stopping $\lambda=2^{-M_0}$, the effective probability is $\lambda_i=\lambda+(1-\lambda)\nu_i$. The new game has the common denominator $N_02^{M_0}$, stored as $(N_0,M_0)$, and cleared residuals remain sparse (\cref{app:state-discounts}).
Games with parity, liminf and limsup objectives are priority games in the sense of Karelović and Zielonka~\cite{KZ2015}, differing only in how states are ranked and rewarded. Following Asadi, Chatterjee, Saona and Svoboda~\cite{ACSS2024}, we approximate them by games where lower ranks stop with much smaller probability. The proof is in \cref{app:priority}.

\begin{theorem}[Priority objectives]
\label{thm:priority}
\Cref{thm:main} extends to parity with integer priorities and to the liminf and limsup of arbitrary rational labels. Priorities and labels may be assigned to states or transitions and are written in binary.
\end{theorem}

\bibliographystyle{ACM-Reference-Format}
\bibliography{bib/references}


\begin{thebibliography}{28}


\ifx \showCODEN    \undefined \def \showCODEN     #1{\unskip}     \fi
\ifx \showISBNx    \undefined \def \showISBNx     #1{\unskip}     \fi
\ifx \showISBNxiii \undefined \def \showISBNxiii  #1{\unskip}     \fi
\ifx \showISSN     \undefined \def \showISSN      #1{\unskip}     \fi
\ifx \showLCCN     \undefined \def \showLCCN      #1{\unskip}     \fi
\ifx \shownote     \undefined \def \shownote      #1{#1}          \fi
\ifx \showarticletitle \undefined \def \showarticletitle #1{#1}   \fi
\ifx \showURL      \undefined \def \showURL       {\relax}        \fi
\providecommand\bibfield[2]{#2}
\providecommand\bibinfo[2]{#2}
\providecommand\natexlab[1]{#1}
\providecommand\showeprint[2][]{arXiv:#2}
\makeatletter
\@ifundefined{NAT@parse@date}{}{\let\NAT@parse@date@orig\NAT@parse@date}
\@ifundefined{NAT@parse@date}{}{\def\NAT@parse@date#1#2#3#4#5#6@@{\NAT@parse@date@orig#1#2#3#4#5#6@@\def\NAT@tempyear{0000}\def\NAT@tempexlab{{?}}\ifx\NAT@year\NAT@tempyear\ifx\NAT@exlab\NAT@tempexlab\def\NAT@date{[n.\,d.]}\else\edef\NAT@date{[n.\,d.]\NAT@exlab}\fi\fi}}
\makeatother

\bibitem[Alur et~al\mbox{.}(2002)]%
        {AHK2002}
\bibfield{author}{\bibinfo{person}{Rajeev Alur}, \bibinfo{person}{Thomas~A.
  Henzinger}, {and} \bibinfo{person}{Orna Kupferman}.}
  \bibinfo{year}{2002}\natexlab{}.
\newblock \showarticletitle{Alternating-time temporal logic}.
\newblock \bibinfo{journal}{\emph{J. ACM}} \bibinfo{volume}{49},
  \bibinfo{number}{5} (\bibinfo{year}{2002}), \bibinfo{pages}{672--713}.
\newblock
\href{https://doi.org/10.1145/585265.585270}{doi:\nolinkurl{10.1145/585265.585270}}


\bibitem[Asadi and Chatterjee(2026)]%
        {AC2026}
\bibfield{author}{\bibinfo{person}{Ali Asadi} {and} \bibinfo{person}{Krishnendu
  Chatterjee}.} \bibinfo{year}{2026}\natexlab{}.
\newblock \bibinfo{title}{The Computational Complexity of Concurrent Stochastic
  Games: Exact Value and Approximation}.
\newblock
\showeprint[arxiv]{2611.30447}~[cs.GT]
\href{https://doi.org/10.48550/arXiv.2611.30447}{doi:\nolinkurl{10.48550/arXiv.2611.30447}}


\bibitem[Asadi et~al\mbox{.}(2024)]%
        {ACSS2024}
\bibfield{author}{\bibinfo{person}{Ali Asadi}, \bibinfo{person}{Krishnendu
  Chatterjee}, \bibinfo{person}{Raimundo Saona}, {and} \bibinfo{person}{Jakub
  Svoboda}.} \bibinfo{year}{2024}\natexlab{}.
\newblock \showarticletitle{Concurrent Stochastic Games with
  Stateful-Discounted and Parity Objectives: Complexity and Algorithms}. In
  \bibinfo{booktitle}{\emph{Foundations of Software Technology and Theoretical
  Computer Science (FSTTCS)}} \emph{(\bibinfo{series}{LIPIcs},
  Vol.~\bibinfo{volume}{323})}. \bibinfo{publisher}{Schloss Dagstuhl --
  Leibniz-Zentrum f{\"u}r Informatik}, \bibinfo{address}{Dagstuhl, Germany},
  \bibinfo{pages}{5:1--5:17}.
\newblock
\href{https://doi.org/10.4230/LIPICS.FSTTCS.2024.5}{doi:\nolinkurl{10.4230/LIPICS.FSTTCS.2024.5}}
\newblock
\shownote{Full version arXiv:2405.02486}.


\bibitem[Attia and Oliu{-}Barton(2019)]%
        {AO2019}
\bibfield{author}{\bibinfo{person}{Luc Attia} {and} \bibinfo{person}{Miquel
  Oliu{-}Barton}.} \bibinfo{year}{2019}\natexlab{}.
\newblock \showarticletitle{A Formula for the Value of a Stochastic Game}.
\newblock \bibinfo{journal}{\emph{Proceedings of the National Academy of
  Sciences}} \bibinfo{volume}{116}, \bibinfo{number}{52}
  (\bibinfo{year}{2019}), \bibinfo{pages}{26435--26443}.
\newblock
\href{https://doi.org/10.1073/pnas.1908643116}{doi:\nolinkurl{10.1073/pnas.1908643116}}


\bibitem[Bose et~al\mbox{.}(2024)]%
        {BIT2024}
\bibfield{author}{\bibinfo{person}{Sougata Bose}, \bibinfo{person}{Rasmus
  Ibsen{-}Jensen}, {and} \bibinfo{person}{Patrick Totzke}.}
  \bibinfo{year}{2024}\natexlab{}.
\newblock \showarticletitle{Bounded-Memory Strategies in Partial-Information
  Games}. In \bibinfo{booktitle}{\emph{ACM/IEEE Symposium on Logic in Computer
  Science (LICS)}}. \bibinfo{publisher}{ACM}, \bibinfo{address}{New York, NY},
  \bibinfo{pages}{17:1--17:14}.
\newblock
\href{https://doi.org/10.1145/3661814.3662096}{doi:\nolinkurl{10.1145/3661814.3662096}}
\newblock
\shownote{Full version arXiv:2405.09406}.


\bibitem[Chatterjee et~al\mbox{.}(2006)]%
        {CAH2006}
\bibfield{author}{\bibinfo{person}{Krishnendu Chatterjee},
  \bibinfo{person}{Luca de Alfaro}, {and} \bibinfo{person}{Thomas~A.
  Henzinger}.} \bibinfo{year}{2006}\natexlab{}.
\newblock \showarticletitle{The complexity of quantitative concurrent parity
  games}. In \bibinfo{booktitle}{\emph{Proceedings of the 17th Annual ACM-SIAM
  Symposium on Discrete Algorithms (SODA)}}. \bibinfo{publisher}{Society for
  Industrial and Applied Mathematics}, \bibinfo{address}{Philadelphia, PA},
  \bibinfo{pages}{678--687}.
\newblock
\href{https://doi.org/10.1145/1109557.1109631}{doi:\nolinkurl{10.1145/1109557.1109631}}


\bibitem[Chatterjee et~al\mbox{.}(2008)]%
        {CMH2008}
\bibfield{author}{\bibinfo{person}{Krishnendu Chatterjee},
  \bibinfo{person}{Rupak Majumdar}, {and} \bibinfo{person}{Thomas~A.
  Henzinger}.} \bibinfo{year}{2008}\natexlab{}.
\newblock \showarticletitle{Stochastic limit-average games are in {EXPTIME}}.
\newblock \bibinfo{journal}{\emph{International Journal of Game Theory}}
  \bibinfo{volume}{37}, \bibinfo{number}{2} (\bibinfo{year}{2008}),
  \bibinfo{pages}{219--234}.
\newblock
\href{https://doi.org/10.1007/s00182-007-0110-5}{doi:\nolinkurl{10.1007/s00182-007-0110-5}}


\bibitem[de~Alfaro and Henzinger(2000)]%
        {AH2000}
\bibfield{author}{\bibinfo{person}{Luca de Alfaro} {and}
  \bibinfo{person}{Thomas~A. Henzinger}.} \bibinfo{year}{2000}\natexlab{}.
\newblock \showarticletitle{Concurrent $\omega$-regular games}. In
  \bibinfo{booktitle}{\emph{15th Annual IEEE Symposium on Logic in Computer
  Science (LICS)}}. \bibinfo{publisher}{IEEE Computer Society},
  \bibinfo{address}{Los Alamitos, CA}, \bibinfo{pages}{141--154}.
\newblock
\href{https://doi.org/10.1109/LICS.2000.855763}{doi:\nolinkurl{10.1109/LICS.2000.855763}}


\bibitem[de~Alfaro et~al\mbox{.}(1998)]%
        {AHK1998}
\bibfield{author}{\bibinfo{person}{Luca de Alfaro}, \bibinfo{person}{Thomas~A.
  Henzinger}, {and} \bibinfo{person}{Orna Kupferman}.}
  \bibinfo{year}{1998}\natexlab{}.
\newblock \showarticletitle{Concurrent reachability games}. In
  \bibinfo{booktitle}{\emph{39th Annual Symposium on Foundations of Computer
  Science (FOCS)}}. \bibinfo{publisher}{IEEE Computer Society},
  \bibinfo{address}{Los Alamitos, CA}, \bibinfo{pages}{564--575}.
\newblock
\href{https://doi.org/10.1109/SFCS.1998.743507}{doi:\nolinkurl{10.1109/SFCS.1998.743507}}


\bibitem[de~Alfaro et~al\mbox{.}(2003)]%
        {AHM2003}
\bibfield{author}{\bibinfo{person}{Luca de Alfaro}, \bibinfo{person}{Thomas~A.
  Henzinger}, {and} \bibinfo{person}{Rupak Majumdar}.}
  \bibinfo{year}{2003}\natexlab{}.
\newblock \showarticletitle{Discounting the future in systems theory}. In
  \bibinfo{booktitle}{\emph{International Colloquium on Automata, Languages and
  Programming (ICALP)}} \emph{(\bibinfo{series}{Lecture Notes in Computer
  Science}, Vol.~\bibinfo{volume}{2719})}. \bibinfo{publisher}{Springer},
  \bibinfo{address}{Berlin, Heidelberg}, \bibinfo{pages}{1022--1037}.
\newblock
\href{https://doi.org/10.1007/3-540-45061-0_79}{doi:\nolinkurl{10.1007/3-540-45061-0_79}}


\bibitem[de~Alfaro et~al\mbox{.}(2000)]%
        {AHM2000}
\bibfield{author}{\bibinfo{person}{Luca de Alfaro}, \bibinfo{person}{Thomas~A.
  Henzinger}, {and} \bibinfo{person}{Freddy Y.~C. Mang}.}
  \bibinfo{year}{2000}\natexlab{}.
\newblock \showarticletitle{The control of synchronous systems}. In
  \bibinfo{booktitle}{\emph{{CONCUR} 2000, Concurrency Theory}}
  \emph{(\bibinfo{series}{Lecture Notes in Computer Science},
  Vol.~\bibinfo{volume}{1877})}. \bibinfo{publisher}{Springer},
  \bibinfo{address}{Berlin, Heidelberg}, \bibinfo{pages}{458--473}.
\newblock
\href{https://doi.org/10.1007/3-540-44618-4_33}{doi:\nolinkurl{10.1007/3-540-44618-4_33}}


\bibitem[de~Alfaro et~al\mbox{.}(2001)]%
        {AHM2001}
\bibfield{author}{\bibinfo{person}{Luca de Alfaro}, \bibinfo{person}{Thomas~A.
  Henzinger}, {and} \bibinfo{person}{Freddy Y.~C. Mang}.}
  \bibinfo{year}{2001}\natexlab{}.
\newblock \showarticletitle{The control of synchronous systems, part {II}}. In
  \bibinfo{booktitle}{\emph{{CONCUR} 2001, Concurrency Theory}}
  \emph{(\bibinfo{series}{Lecture Notes in Computer Science},
  Vol.~\bibinfo{volume}{2154})}. \bibinfo{publisher}{Springer},
  \bibinfo{address}{Berlin, Heidelberg}, \bibinfo{pages}{566--581}.
\newblock
\href{https://doi.org/10.1007/3-540-44685-0_38}{doi:\nolinkurl{10.1007/3-540-44685-0_38}}


\bibitem[de~Alfaro and Majumdar(2001)]%
        {AM2001}
\bibfield{author}{\bibinfo{person}{Luca de Alfaro} {and} \bibinfo{person}{Rupak
  Majumdar}.} \bibinfo{year}{2001}\natexlab{}.
\newblock \showarticletitle{Quantitative solution of $\omega$-regular games}.
  In \bibinfo{booktitle}{\emph{Proceedings of the 33rd Annual ACM Symposium on
  Theory of Computing (STOC)}}. \bibinfo{publisher}{ACM}, \bibinfo{address}{New
  York, NY}, \bibinfo{pages}{675--683}.
\newblock
\href{https://doi.org/10.1145/380752.380871}{doi:\nolinkurl{10.1145/380752.380871}}


\bibitem[Etessami and Yannakakis(2008)]%
        {EY2008}
\bibfield{author}{\bibinfo{person}{Kousha Etessami} {and}
  \bibinfo{person}{Mihalis Yannakakis}.} \bibinfo{year}{2008}\natexlab{}.
\newblock \showarticletitle{Recursive concurrent stochastic games}.
\newblock \bibinfo{journal}{\emph{Logical Methods in Computer Science}}
  \bibinfo{volume}{4}, \bibinfo{number}{4} (\bibinfo{year}{2008}),
  \bibinfo{pages}{1--21}.
\newblock
\href{https://doi.org/10.2168/LMCS-4(4:7)2008}{doi:\nolinkurl{10.2168/LMCS-4(4:7)2008}}


\bibitem[Everett(1957)]%
        {E1957}
\bibfield{author}{\bibinfo{person}{Hugh Everett}.}
  \bibinfo{year}{1957}\natexlab{}.
\newblock \showarticletitle{Recursive Games}.
\newblock In \bibinfo{booktitle}{\emph{Contributions to the Theory of Games,
  Volume III}}. \bibinfo{series}{Annals of Mathematics Studies},
  Vol.~\bibinfo{volume}{39}. \bibinfo{publisher}{Princeton University Press},
  \bibinfo{address}{Princeton, NJ}, \bibinfo{pages}{47--78}.
\newblock
\href{https://doi.org/10.1515/9781400829156-014}{doi:\nolinkurl{10.1515/9781400829156-014}}


\bibitem[Filar and Vrieze(2012)]%
        {FV2012}
\bibfield{author}{\bibinfo{person}{Jerzy Filar} {and} \bibinfo{person}{Koos
  Vrieze}.} \bibinfo{year}{2012}\natexlab{}.
\newblock \bibinfo{booktitle}{\emph{{Competitive Markov Decision Processes}}}.
\newblock \bibinfo{publisher}{Springer}, \bibinfo{address}{New York, NY}.
\newblock
\href{https://doi.org/10.1007/978-1-4612-4054-9}{doi:\nolinkurl{10.1007/978-1-4612-4054-9}}
\newblock
\shownote{Electronic edition, originally published in 1997}.


\bibitem[Frederiksen and Miltersen(2013)]%
        {FMB2013}
\bibfield{author}{\bibinfo{person}{S{\o}ren Kristoffer~Stiil Frederiksen} {and}
  \bibinfo{person}{Peter~Bro Miltersen}.} \bibinfo{year}{2013}\natexlab{}.
\newblock \showarticletitle{Approximating the Value of a Concurrent
  Reachability Game in the Polynomial Time Hierarchy}. In
  \bibinfo{booktitle}{\emph{International Symposium on Algorithms and
  Computation (ISAAC)}}. \bibinfo{publisher}{Springer},
  \bibinfo{address}{Berlin, Heidelberg}, \bibinfo{pages}{457--467}.
\newblock
\showISBNx{978-3-642-45030-3}
\href{https://doi.org/10.1007/978-3-642-45030-3_43}{doi:\nolinkurl{10.1007/978-3-642-45030-3_43}}


\bibitem[Gillette(1957)]%
        {G1957}
\bibfield{author}{\bibinfo{person}{Dean Gillette}.}
  \bibinfo{year}{1957}\natexlab{}.
\newblock \showarticletitle{Stochastic Games with Zero Stop Probabilities}.
\newblock In \bibinfo{booktitle}{\emph{Contributions to the Theory of Games,
  Volume {III}}}. \bibinfo{series}{Annals of Mathematics Studies},
  Vol.~\bibinfo{volume}{39}. \bibinfo{publisher}{Princeton University Press},
  \bibinfo{address}{Princeton, NJ}, \bibinfo{pages}{179--187}.
\newblock
\href{https://doi.org/10.1515/9781400882151-011}{doi:\nolinkurl{10.1515/9781400882151-011}}


\bibitem[Gimbert and Zielonka(2005)]%
        {GZ2005}
\bibfield{author}{\bibinfo{person}{Hugo Gimbert} {and}
  \bibinfo{person}{Wies{\l}aw Zielonka}.} \bibinfo{year}{2005}\natexlab{}.
\newblock \showarticletitle{Discounting infinite games but how and why?}
\newblock \bibinfo{journal}{\emph{Electronic Notes in Theoretical Computer
  Science}} \bibinfo{volume}{119}, \bibinfo{number}{1} (\bibinfo{year}{2005}),
  \bibinfo{pages}{3--9}.
\newblock


\bibitem[Hansen et~al\mbox{.}(2014)]%
        {HIM2014}
\bibfield{author}{\bibinfo{person}{Kristoffer~Arnsfelt Hansen},
  \bibinfo{person}{Rasmus Ibsen{-}Jensen}, {and} \bibinfo{person}{Peter~Bro
  Miltersen}.} \bibinfo{year}{2014}\natexlab{}.
\newblock \showarticletitle{The Complexity of Solving Reachability Games Using
  Value and Strategy Iteration}.
\newblock \bibinfo{journal}{\emph{Theory of Computing Systems}}
  \bibinfo{volume}{55}, \bibinfo{number}{2} (\bibinfo{year}{2014}),
  \bibinfo{pages}{380--403}.
\newblock
\href{https://doi.org/10.1007/s00224-013-9524-6}{doi:\nolinkurl{10.1007/s00224-013-9524-6}}
\newblock
\shownote{Full version arXiv:1007.1812}.


\bibitem[Hansen et~al\mbox{.}(2011)]%
        {HKLMT2011}
\bibfield{author}{\bibinfo{person}{Kristoffer~Arnsfelt Hansen},
  \bibinfo{person}{Michal Kouck{\'{y}}}, \bibinfo{person}{Niels Lauritzen},
  \bibinfo{person}{Peter~Bro Miltersen}, {and} \bibinfo{person}{Elias~P.
  Tsigaridas}.} \bibinfo{year}{2011}\natexlab{}.
\newblock \showarticletitle{Exact Algorithms for Solving Stochastic Games}. In
  \bibinfo{booktitle}{\emph{Symposium on Theory of Computing (STOC)}}.
  \bibinfo{publisher}{ACM}, \bibinfo{address}{New York, NY},
  \bibinfo{pages}{205--214}.
\newblock
\href{https://doi.org/10.1145/1993636.1993665}{doi:\nolinkurl{10.1145/1993636.1993665}}
\newblock
\shownote{Full version arXiv:1202.3898}.


\bibitem[Hansen et~al\mbox{.}(2009)]%
        {HKM2009}
\bibfield{author}{\bibinfo{person}{Kristoffer~Arnsfelt Hansen},
  \bibinfo{person}{Michal Kouck{\'y}}, {and} \bibinfo{person}{Peter~Bro
  Miltersen}.} \bibinfo{year}{2009}\natexlab{}.
\newblock \showarticletitle{Winning Concurrent Reachability Games Requires
  Doubly-Exponential Patience}. In \bibinfo{booktitle}{\emph{ACM/IEEE Symposium
  on Logic in Computer Science (LICS)}}. \bibinfo{publisher}{IEEE Computer
  Society}, \bibinfo{address}{Los Alamitos, CA}, \bibinfo{pages}{332--341}.
\newblock
\href{https://doi.org/10.1109/LICS.2009.44}{doi:\nolinkurl{10.1109/LICS.2009.44}}


\bibitem[Karelovi{\'c} and Zielonka(2015)]%
        {KZ2015}
\bibfield{author}{\bibinfo{person}{Bruno Karelovi{\'c}} {and}
  \bibinfo{person}{Wies{\l}aw Zielonka}.} \bibinfo{year}{2015}\natexlab{}.
\newblock \showarticletitle{Nearest Fixed Points and Concurrent Priority
  Games}. In \bibinfo{booktitle}{\emph{Fundamentals of Computation Theory
  (FCT)}} \emph{(\bibinfo{series}{LNCS}, Vol.~\bibinfo{volume}{9210})}.
  \bibinfo{publisher}{Springer}, \bibinfo{address}{Cham, Switzerland},
  \bibinfo{pages}{381--393}.
\newblock
\href{https://doi.org/10.1007/978-3-319-22177-9_29}{doi:\nolinkurl{10.1007/978-3-319-22177-9_29}}
\newblock
\shownote{Full version: \emph{Fixed Point Solution to Stochastic Priority
  Games},
  \url{https://www.irif.fr/~zielonka/MyPapers/ConcurrentPriorityGames/ConcurrentPriority.pdf}}.


\bibitem[Martin(1998)]%
        {M1998}
\bibfield{author}{\bibinfo{person}{Donald~A. Martin}.}
  \bibinfo{year}{1998}\natexlab{}.
\newblock \showarticletitle{The determinacy of {Blackwell} games}.
\newblock \bibinfo{journal}{\emph{The Journal of Symbolic Logic}}
  \bibinfo{volume}{63}, \bibinfo{number}{4} (\bibinfo{year}{1998}),
  \bibinfo{pages}{1565--1581}.
\newblock
\href{https://doi.org/10.2307/2586667}{doi:\nolinkurl{10.2307/2586667}}


\bibitem[Mertens and Neyman(1981)]%
        {MN1981}
\bibfield{author}{\bibinfo{person}{Jean-Fran{\c{c}}ois Mertens} {and}
  \bibinfo{person}{Abraham Neyman}.} \bibinfo{year}{1981}\natexlab{}.
\newblock \showarticletitle{Stochastic Games}.
\newblock \bibinfo{journal}{\emph{International Journal of Game Theory}}
  \bibinfo{volume}{10}, \bibinfo{number}{2} (\bibinfo{year}{1981}),
  \bibinfo{pages}{53--66}.
\newblock
\href{https://doi.org/10.1007/BF01769259}{doi:\nolinkurl{10.1007/BF01769259}}


\bibitem[Oliu-Barton(2021)]%
        {O2021}
\bibfield{author}{\bibinfo{person}{Miquel Oliu-Barton}.}
  \bibinfo{year}{2021}\natexlab{}.
\newblock \showarticletitle{New Algorithms for Solving Zero-Sum Stochastic
  Games}.
\newblock \bibinfo{journal}{\emph{Mathematics of Operations Research}}
  \bibinfo{volume}{46}, \bibinfo{number}{1} (\bibinfo{year}{2021}),
  \bibinfo{pages}{255--267}.
\newblock
\href{https://doi.org/10.1287/moor.2020.1055}{doi:\nolinkurl{10.1287/moor.2020.1055}}


\bibitem[{OpenAI}(2026)]%
        {OAI2026}
\bibfield{author}{\bibinfo{person}{{OpenAI}}.} \bibinfo{year}{2026}\natexlab{}.
\newblock \bibinfo{title}{Strongly Polynomial Linear Programming}.
\newblock
\urldef\tempurl%
\url{https://mathcommunity.github.io/oai-math-revised/papers/Strongly-polynomial-linear-programming-November-24-2026/paper.pdf}
\showURL{%
\tempurl}
\newblock
\shownote{Preprint, 24 November 2026}.


\bibitem[Shapley(1953)]%
        {S1953}
\bibfield{author}{\bibinfo{person}{Lloyd~S. Shapley}.}
  \bibinfo{year}{1953}\natexlab{}.
\newblock \showarticletitle{Stochastic Games}.
\newblock \bibinfo{journal}{\emph{Proceedings of the National Academy of
  Sciences}}  \bibinfo{volume}{39} (\bibinfo{year}{1953}),
  \bibinfo{pages}{1095--1100}.
\newblock
\href{https://doi.org/10.1073/pnas.39.10.1095}{doi:\nolinkurl{10.1073/pnas.39.10.1095}}


\end{thebibliography}

\clearpage
\appendix
\crefalias{section}{appendix}
\crefalias{subsection}{subappendix}
\crefname{appendix}{Appendix}{Appendices}
\Crefname{appendix}{Appendix}{Appendices}
\crefname{subappendix}{Appendix}{Appendices}
\Crefname{subappendix}{Appendix}{Appendices}
\section{Bounds on the Discount}
\label{app:discount}

\Cref{lem:discount} is \cite[Theorem~3]{O2021}, proved by the determinant method of Attia and Oliu-Barton~\cite{AO2019}. See also Hansen, Koucký, Lauritzen, Miltersen and Tsigaridas~\cite[Proposition~22 of the full version]{HKLMT2011} for another sufficient exponent of polynomial binary length.
We give an independent proof by the same method. The algorithm needs only the exponent $M$, so it suffices to give an explicit $M$ of polynomial binary length. The constants below are those of the Lean development (\cref{tab:lean}). The proof also serves as the one-variable template for \cref{prop:several-discounts}, and for reachability objectives it avoids the theorem of Mertens and Neyman.

Let $n$ be the number of states and let $\card\actions$ and $\card B$ be the numbers of actions, padded by duplicates so that every state has the same action sets, which changes no value.
Let $N_0$ be a common denominator of all probabilities and rewards, let $R_{\mathrm{stat}}=\card\actions^n$ and $C=\card B^n$ be the numbers of pure stationary strategies, and for a precision $r\in\N$ define the scalar coefficient bound $U_r$, the certificate bound $B_r$ and the discount bound $T(r)$ by
\begin{equation}
\label{eq:discount-bound}
\begin{aligned}
    U_r&=r+n\bigl(\bit(n)+\bit(N_0)+2\bigr)+1,\\
    B_r&=R_{\mathrm{stat}}\bigl(\bit(R_{\mathrm{stat}})+\bit(R_{\mathrm{stat}}+C)+2U_r\bigr),\\
    T(r)&=2B_r+\bit(R_{\mathrm{stat}})+U_r+2 .
\end{aligned}
\end{equation}

\begin{proposition}
\label{prop:discount}
For all $0<\lambda,\lambda'\le2^{-T(r)}$ we have $\norm{v^\lambda-v^{\lambda'}}\le2^{-r}$.
Consequently the limit $v^0=\lim_{\lambda\to0}v^\lambda$ exists and $\norm{v^\lambda-v^0}\le2^{-r}$ for all $0<\lambda\le2^{-T(r)}$.
\end{proposition}

\Cref{lem:discount} follows with $M=T(a)$: by the theorem of Mertens and Neyman~\cite{MN1981} the limit-average value $v$ exists and equals $v^0$, and $T(a)$ has polynomial binary length, since $\bit(R_{\mathrm{stat}})+\bit(C)=O\bigl(n(\bit\card\actions+\bit\card B)\bigr)$ and $\bit(N_0)$ is at most the length of the input.

\mypar{Comparison with a dyadic threshold}
Fix a state $i$, a precision $r$ and a threshold $z=l\,2^{-r}\in[0,1]$ with $l\in\Z$.
Consider the matrix $W$ with one row for every pure stationary strategy of Max and one column for every pure stationary strategy of Min.
For a pair, let $P$ be the resulting transition matrix of the induced Markov chain and let $\rho$ be its vector of expected rewards. Put
\[
    E=N_0\bigl(I-(1-\lambda)P\bigr),
\]
let $E_i$ be $E$ with its $i$th column replaced by $N_0\lambda\rho$, and let the entry of $W$ be $2^r\det E_i-l\det E$.
The entries of $E$, $E_i$ and $W$ are polynomials in $\lambda$ with integer coefficients, because $N_0P$ and $N_0\rho$ are integral.
For $0<\lambda\le1$ the matrix $I-(1-\lambda)P$ is invertible, as $(1-\lambda)P$ is a contraction, and its determinant is positive by continuity from $\lambda=1$.
The discounted value of the pair is $\bigl(I-(1-\lambda)P\bigr)^{-1}\lambda\rho$ at state $i$, so by Cramer's rule the sign of the entry of $W$ is the sign of that value minus $z$.

\begin{lemma}
\label{lem:mixing}
If $v^\lambda_i>z$ then there is a product distribution $x\in\dist(\actions^n)$ with $x^\top W>0$, and if $v^\lambda_i<z$ then there is a product distribution $y\in\dist(B^n)$ with $Wy<0$.
\end{lemma}
\begin{proof}
Let $x^*$ be an optimal stationary mixed strategy for Max in the $\lambda$-discounted game. It induces a product distribution $x$ on pure stationary strategies by sampling one action independently at each state from $x^*$.
For a fixed column, both $\det E_i$ and $\det E$ are multilinear in the rows of $P$ and $\rho$ belonging to the distinct states, so their expectations under $x$ equal the determinants formed from $x^*$ itself.
Against any pure stationary strategy of Min the value of $x^*$ is at least $v^\lambda_i>z$, so the corresponding entry of $x^\top W$ is positive. The second claim is symmetric.
\end{proof}

\mypar{The sign cannot change on the initial interval}
All entries of $W$ are integer polynomials in $\lambda$, and by expanding the determinants their coefficients have absolute sum at most $2^{U_r}$.

\begin{lemma}
\label{lem:feasible}
Let $F$ be a matrix with $k$ columns and $b$ a vector, all of whose entries are integer polynomials in $\lambda$ with coefficients of absolute sum at most $S\ge1$, and let $\kappa$ be the number of constraints of the system $Fx\ge b$, $x\ge0$, counting the $k$ sign constraints. Here $b$ denotes a generic right-hand side.
If the system is feasible at some $\lambda$, then it has a solution $x=p/d$ where $d$ and the entries of $p$ are polynomials in $\lambda$ with coefficients of absolute sum at most $k!\,\bigl(\kappa S^2\bigr)^{k}$ and $d\ne0$.
\end{lemma}
\begin{proof}
Among the solutions choose one with as many tight constraints as possible. Their normal vectors span $\R^k$; otherwise one could move in their common kernel, and since the constraints $x\ge0$ are part of the system, the movement meets a new constraint before leaving the feasible region, by boundedness in that direction or by tightening a sign constraint.
Let $F_Q$ and $b_Q$ consist of the tight constraints, with a unit row and right-hand side $0$ for each tight sign constraint. The solution satisfies $F_Q^\top F_Qx=F_Q^\top b_Q$, which by Cramer's rule gives $x=p/d$ with $d=\det(F_Q^\top F_Q)\ne0$ and $p$ the corresponding cofactor vector.
Each entry of $F_Q^\top F_Q$ and of $F_Q^\top b_Q$ is a sum of at most $\kappa$ products of two entries, so its coefficient sum is at most $\kappa S^2$. Now $d$ and the entries of $p$ are determinants of order $k$ in such entries, and expanding them into $k!$ products gives the bound $k!\,(\kappa S^2)^k$.
\end{proof}

Apply \cref{lem:feasible} to the system $W^\top x\ge\one$, $x\ge0$, which expresses that Max wins strictly in $W$: it has $k=R_{\mathrm{stat}}$ variables, $\kappa=R_{\mathrm{stat}}+C$ constraints including the sign constraints, and $S\le2^{U_r}$.
The resulting $d$ and $p$ have coefficient sums at most $R_{\mathrm{stat}}!\,\bigl((R_{\mathrm{stat}}+C)2^{2U_r}\bigr)^{R_{\mathrm{stat}}}\le2^{B_r}$, since $R_{\mathrm{stat}}!\le R_{\mathrm{stat}}^{R_{\mathrm{stat}}}$, $R_{\mathrm{stat}}<2^{\bit(R_{\mathrm{stat}})}$ and $R_{\mathrm{stat}}+C<2^{\bit(R_{\mathrm{stat}}+C)}$, and each of the polynomials $d$, $d\,p$ and $d\,(W^\top p-\one d)$ in the certificate has coefficient sum at most $2^{T(r)-1}$.
The condition $d\ne0$ makes $p/d$ defined, $d\,p\ge0$ checks $x\ge0$, and $d\,(W^\top p-\one d)\ge0$ checks $W^\top x\ge\one$, since $d\,p=d^2x$ and $d\,(W^\top p-\one d)=d^2(W^\top x-\one)$.
A non-zero integer polynomial $f$ with coefficient sum at most $2^{T(r)-1}$ has constant sign on $(0,2^{-T(r)}]$: dividing by the largest power of $\lambda$ that divides $f$, the remaining constant coefficient is a non-zero integer, while the rest of the polynomial has absolute value at most $2^{T(r)-1}2^{-T(r)}\le1/2$ there.
The zero polynomial is identically zero.

So if Max wins strictly in $W$ at one $\lambda$ in $(0,2^{-T(r)}]$, then the same certificate is valid throughout the interval, and Min cannot win strictly anywhere in it.

\begin{proof}[Proof of \cref{prop:discount}]
Suppose $v^\lambda_i-v^{\lambda'}_i>2^{-r}$ for some state $i$ and $\lambda,\lambda'\le2^{-T(r)}$.
Values lie in $[0,1]$, so some threshold $z=l2^{-r}$ with $l\in\Z$ satisfies $v^{\lambda'}_i<z<v^\lambda_i$.
By \cref{lem:mixing}, Max wins strictly in $W$ at $\lambda$ and Min wins strictly at $\lambda'$, which the previous paragraph excludes.
The Cauchy criterion then gives the limit, and letting $\lambda'$ tend to $0$ gives the bound.
\end{proof}

\mypar{Reachability without Mertens--Neyman}
For reachability objectives one can avoid the appeal to~\cite{MN1981}.
Make the targets absorbing with reward $1$ and all other rewards $0$. As $\lambda$ decreases the discounted payoff increases, so $v^\lambda$ increases to some $v^0\in[0,1]^n$, and $v^0$ is at most the value since the reachability payoff dominates every discounted payoff.
By continuity $v^0$ is a fixed point of the undiscounted operator $F$, with $F_i(z)=1$ at targets and $F_i(z)=\val[\sum_j\trans(i,\alpha,\beta)(j)z_j]$ elsewhere.
Let Min play mixtures attaining the minimum at $v^0$. Under any strategy of Max the expected value of $v^0$ at the next state is at most its current value, and the indicator of the target set is bounded by $v^0$, so the probability of reaching a target within $t$ stages is at most $v^0_i$ for every $t$.
Hence the value is $v^0$, even though $F$ may have other fixed points.

\mypar{Exponential discount exponents}
The two-action Purgatory game of Hansen, Koucký and Miltersen~\cite{HKM2009} with $2k$ non-terminal states, $k\ge4$, has initial value $1$, but the value of reaching the target within $t_0=2^{2^k-1}$ rounds is at most $3\cdot2^{-k}<1/4$~\cite[Lemma~1 and Corollary~9 of the full version]{HIM2014}.
If the target is absorbing with reward $1$ and all other rewards are $0$, the discounted value is at most $1/4+(1-2^{-M})^{t_0}$: a later hit contributes only if the game survives the first $t_0$ rounds.
For $M\le2^k-1$, the second term is at most $e^{-1}$, so even error $1/4$ requires $M\ge2^k$.
Thus $M$ can be exponential in the size of the game, while an exponent of polynomial binary length suffices by \cref{prop:discount}.

\mypar{Other succinct discounts}
Our main theorem uses discount factors of the special form $2^{-M}$ only for convenience.
For $\lambda=c/d\in[2^{-M}/2,1)$ with positive integers $c,d$ given as short signed sums of powers of two, the estimates of \cref{sec:bounds} hold with $\lambda\delta/32$ in place of $\lambda\delta/64$ in \cref{eq:small-sigma}, which still gives $\lambda(1-\sigma)\delta-2\hat ng\ge\lambda\delta/2=\mu$ in the proof of \cref{lem:short-bounds}, and the scaled residual of \cref{eq:scaled} becomes
\[
    (d-c)\sum_{j\in\states}N_0\trans(i,\alpha,\beta)(j)\,p_j+2^Hc\,N_0\rew(i,\alpha,\beta)-d\,N_0\,p_i ,
\]
whose entries are again short signed sums of powers of two, with a margin of at least $cN_02^H\delta/2\ge1$.

\section{Proof of the Sparse Search Theorem}
\label{app:search}

We prove \cref{thm:search}, following the outline in \cref{sec:search}.
The weighted objective, the feedback from a recursive call, the thresholds and pivots, and the argument that failed calls are paid for in \cref{app:experts,app:recursion,app:progress,app:weights} follow~\cite[Sections~6.1--6.5]{OAI2026}.
The code representation in \cref{app:experts} and the implementations in \cref{app:sparsity,app:local,app:counting} replace~\cite[Section~6.6]{OAI2026}, which needs targets of polynomial binary length.
\Cref{app:experts,app:recursion,app:progress,app:weights} prove correctness; \cref{app:sparsity,app:local,app:counting} implement the proposals.
Throughout, fix $N,K\ge1$ and $J\ge0$, let $m=J+K$ and let $L:\Z^N\to\{-1,1\}^N$ be the function the algorithm queries.
Recall that a hypothesis is a pair $(h,b)$ of a sign and a target vector, that $d_i(p)=h(b_i-p_i)$, and that consistency is \cref{eq:consistent}.

\subsection{Experts}
\label{app:experts}

A \emph{code} is a pair of binary masks of length $m$, each with at most $K$ ones. Its \emph{value} is the first mask read as an integer minus the second.
Every $(J,K)$-sparse integer is the value of some code: collect the positive and the negative terms separately, and note that two equal powers in the same sign can be replaced by one power one higher, so that at most $K$ ones per mask suffice.
Distinct codes of equal value are kept apart. The number of codes and the number of \emph{atoms}, which are pairs of a coordinate and a code, are
\[
    C=\Bigl(\sum_{j\le K}\binom mj\Bigr)^2\le(m+1)^{2K},\qquad Z=NC .
\]
For $j\le K$ compute $\binom mj=m(m-1)\cdots(m-j+1)/j!$ by exact division. Each product uses at most $K$ factors of $\bit(m)$ bits, so the time is polynomial in $N$, $K$ and $\bit(m)$.

Let $D_{\mathrm{rec}}=10\bit(N)+1$ be the \emph{depth} of the recursion.
The root has level $D_{\mathrm{rec}}$ and leaves have level $0$. A call at level $\ell_{\mathrm{lev}}$ receives the history entries $P^{\mathrm{hist}}_{\ell_{\mathrm{lev}}},\ldots,P^{\mathrm{hist}}_{D_{\mathrm{rec}}}$, with $P^{\mathrm{hist}}_{D_{\mathrm{rec}}}=0$ initially.

An \emph{expert} consists of a sign $h\in\{-1,1\}$, an ordered pair of guessed atoms, and optionally a separate \emph{pivot} atom $\mathfrak c$ together with a level $j$.
For an atom $u$ with code value $z_u^{\mathrm{code}}$ on coordinate $i(u)$ write
\[
    \gamma_u(p)\eqdef h\,(z_u^{\mathrm{code}}-p_{i(u)}) .
\]
Only the two guessed atoms enter its loss; the pivot determines the threshold.
An expert without a pivot is always active with threshold $t=0$. At a call of level $\ell_{\mathrm{lev}}$, a pivot at $j$ is active if $\ell_{\mathrm{lev}}\le j$, with threshold $t=\gamma_{\mathfrak c}(P^{\mathrm{hist}}_j)$. Otherwise the expert is \emph{dormant} and has only the null option, with loss and gain zero.
The number of experts is at most
\begin{equation}
\label{eq:expert-count}
    E_{\mathrm{count}}=2Z^2\bigl(1+(D_{\mathrm{rec}}+1)Z\bigr),\qquad\text{and}\qquad
    P_{\mathrm{budget}}\eqdef2+3\bigl(\bit(N)+2K\bit(m)\bigr)+\bit(D_{\mathrm{rec}}+1)\ \ge\ \ln(1+E_{\mathrm{count}}) .
\end{equation}
Experts are never listed. Only the total weight of all experts that behave identically is ever computed, in \cref{app:counting}.

\mypar{The weighted objective}
Each expert $e$ carries an integer \emph{score} $s_e$, initially $0$, and the weight $\beta^{s_e}$ for $\beta=129/128$.
An active expert's \emph{loss} at $p\in\R^N$ is
\[
    \operatorname{loss}_e(p)\eqdef\max\bigl(\{0\}\cup\{\gamma_u(p)-t_e: u\text{ one of the two guessed atoms of }e\}\bigr),
\]
where the summand $0$ is called the \emph{null option}: an expert may always decline to guess.
Given positive weights $\varpi_e$, the \emph{proposal} is the lexicographically least minimiser $p$ of $\sum_e\varpi_e\operatorname{loss}_e(p)$.
It exists: for each coordinate and each sign there is an expert whose two atoms are the code $0$ on that coordinate, and these experts alone force $\sum_e\varpi_e\operatorname{loss}_e(p)\ge\varepsilon\norm p$ for some $\varepsilon>0$, while all losses are non-negative, so the sublevel sets are compact.
Minimising the coordinates in turn among the minimisers defines the lexicographically least one.
\Cref{app:sparsity,app:local} show that it is a short sparse vector and how to compute it.

\mypar{Rewards}
Given the proposal $p$ and a later vector $x$, define the \emph{feedback}
\[
    f^{\mathrm{back}}_i\eqdef\begin{cases}\sgn(x_i-p_i)&\text{if }x_i\ne p_i,\\ L_i(x)&\text{if }x_i=p_i.\end{cases}
\]
An atom on coordinate $i$ \emph{earns} $hf^{\mathrm{back}}_i$ and the null option earns $0$.
The \emph{gain} $G_e\in\{-1,0,1\}$ of expert $e$ is the least amount earned by either guessed atom or the null option attaining the maximum in $\operatorname{loss}_e(p)$.

\begin{lemma}[First-order optimality]
\label{lem:optimality}
$\sum_e\varpi_eG_e\le0$.
\end{lemma}
\begin{proof}
The right derivative of $\operatorname{loss}_e$ at $p$ in the direction $f^{\mathrm{back}}$ is the largest derivative among the options attaining the maximum, and an option on coordinate $i$ contributes $-hf^{\mathrm{back}}_i$, while the null option contributes $0$. So this derivative is $-G_e$.
The right derivative of the weighted sum at its minimiser is non-negative.
\end{proof}

\begin{lemma}[Gain from a true guess]
\label{lem:true-guess}
Let $(h,b)$ be a hypothesis consistent with $L$, and let $t'\ge0$ be such that $d_i(x)\le t'$ for all $i$.
Let $e$ be an expert with sign $h$ one of whose guessed atoms $u$ has code value $b_i$ on coordinate $i$ and satisfies $\gamma_u(p)\ge t'$. Then that atom earns $1$.
\end{lemma}
\begin{proof}
Here $\gamma_u=d_i$, so $d_i(p)\ge t'\ge d_i(x)$.
If $d_i(p)>d_i(x)$ then $h(x_i-p_i)>0$, so $hf^{\mathrm{back}}_i=1$.
If $d_i(p)=d_i(x)$ then $x_i=p_i$ and $d_i(x)=t'\ge0$ is a maximal non-negative deficit at $x$, so consistency gives $L_i(x)=h$ and again $hf^{\mathrm{back}}_i=1$.
\end{proof}

\subsection{The recursion}
\label{app:recursion}

In outline, the search runs multiplicative weights over the experts. At every probe it proposes the minimiser of the weighted loss, asks a recursive call for feedback on that proposal, and rewards the experts accordingly.
The analysis follows a probability distribution on the true atoms, which doubles the mass of the atoms the proposal gets wrong. The depth $D_{\mathrm{rec}}$ is chosen so that a median at the bottom of the recursion that violated its threshold would give one true atom more than all of the mass (\cref{lem:leaf}).
Pivots let a child work with a raised threshold, so that progress made at one level is not lost at the next.

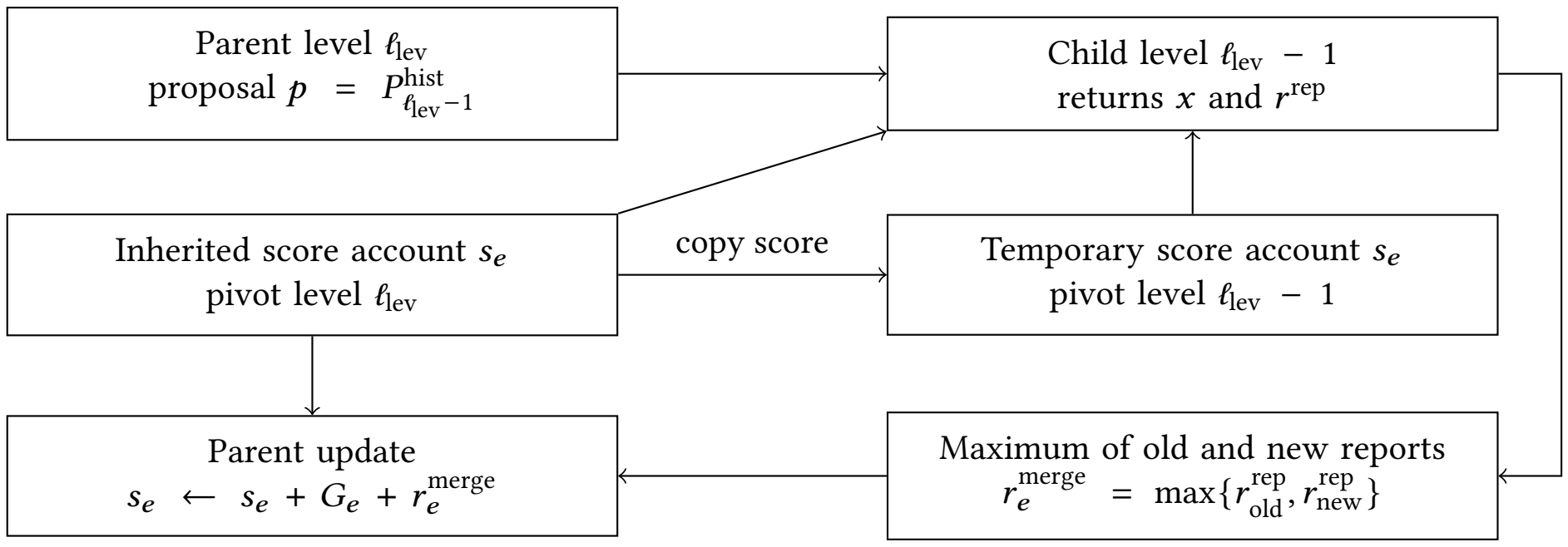
\begin{figure}[ht]
\centering
\begin{tikzpicture}[every node/.style={font=\small,align=center},box/.style={draw,text width=4.5cm,inner sep=5pt}]
\node[box] (proposal) at (0,0) {Parent level $\ell_{\mathrm{lev}}$\\proposal $p=P^{\mathrm{hist}}_{\ell_{\mathrm{lev}}-1}$};
\node[box] (child) at (7,0) {Child level $\ell_{\mathrm{lev}}-1$\\returns $x$ and $r^{\mathrm{rep}}$};
\node[box] (inherited) at (0,-1.6) {Inherited score account $s_e$\\pivot level $\ell_{\mathrm{lev}}$};
\node[box] (temporary) at (7,-1.6) {Temporary score account $s_e$\\pivot level $\ell_{\mathrm{lev}}-1$};
\node[box] (update) at (0,-3.2) {Parent update\\$s_e\gets s_e+G_e+r^{\mathrm{merge}}_e$};
\node[box] (merge) at (7,-3.2) {Maximum of old and new reports\\$r^{\mathrm{merge}}_e=\max\{r^{\mathrm{rep}}_{\mathrm{old}},r^{\mathrm{rep}}_{\mathrm{new}}\}$};
\draw[->] (proposal) -- (child);
\draw[->] (inherited) -- node[above]{copy score} (temporary);
\draw[->] (inherited.north east) -- (child.south west);
\draw[->] (temporary) -- (child);
\draw[->] (inherited) -- (update);
\draw[->] (child.east) -- ++(.5,0) |- (merge.east);
\draw[->] (merge) -- (update);
\end{tikzpicture}
\caption{One probe, showing an expert pivoting at the parent level. The root has level $D_{\mathrm{rec}}$. The returned vector $x$ determines $G$; the temporary account is discarded after its report is merged.}
\Description{The parent sends its proposal and a copy of a pivot score to the child. The child returns an answer and two reports. The parent adds the gain and the larger report to its score.}
\label{fig:search-probe}
\end{figure}

A call at level $\ell_{\mathrm{lev}}$ receives the queries $P^{\mathrm{hist}}_{\ell_{\mathrm{lev}}},\ldots,P^{\mathrm{hist}}_{D_{\mathrm{rec}}}$ of its ancestors and the current scores, and returns a vector and one non-negative integer \emph{report} per expert.
A call at level $0$ returns the coordinatewise median of $P^{\mathrm{hist}}_0,\ldots,P^{\mathrm{hist}}_{D_{\mathrm{rec}}-1}$ and all reports $0$.
A call at level $\ell_{\mathrm{lev}}>0$ makes $T$ probes, where $T=2^{20}$, except at the root, which makes
\[
    T_r=2^{20}+65\,536\,P_{\mathrm{budget}} .
\]
Inherited experts keep their score accounts. New pivot copies use separate temporary accounts; their reports are merged into the inherited accounts before the temporary copies are discarded.
Each probe consists of three steps (\cref{fig:search-probe}).
\begin{enumerate}
    \item \emph{Propose.} Compute the proposal $p$ for the current scores and store it as $P^{\mathrm{hist}}_{\ell_{\mathrm{lev}}-1}$.
    \item \emph{Recurse.} For every sign and every triple of atoms, copy the score of the expert pivoting at level $\ell_{\mathrm{lev}}$ to the expert with the same atoms pivoting at the new level $\ell_{\mathrm{lev}}-1$.
    Run the child once. It returns a vector $x$ and reports. Merge the reports of each old and new copy by taking their maximum, and call the resulting vector $r^{\mathrm{merge}}$.
    \item \emph{Update.} Compute the gains $G$ from $x$ as above and add $G+r^{\mathrm{merge}}$ to the scores. Discard the pivots at level $\ell_{\mathrm{lev}}-1$ before the next probe.
\end{enumerate}

The call returns the coordinatewise median of the $T$ vectors returned by its children, and, if the scores changed from $s$ to $y$, the reports
\begin{equation}
\label{eq:report}
    r^{\mathrm{rep}}_e=\max\{0,\,y_e-s_e-T/128\} .
\end{equation}
The output of the algorithm is the vector returned by the root.
Write $T_{\mathrm{probe}}=T_r$ at the root and $T_{\mathrm{probe}}=2^{20}$ below it; in each call the local probe count is $T=T_{\mathrm{probe}}$.

A coordinatewise median is used because a violated inequality in one coordinate of the median is violated in that same coordinate by at least half of the inputs. Choose a median among the entries, for instance by duplicating the first one if their number is even.

\begin{lemma}[Number of queries]
\label{lem:probes}
The algorithm makes at most $2T_r\bigl(2(N+1)\bigr)^{200}$ queries, which is polynomial in $N$, $K$ and $\bit(J)$.
\end{lemma}
\begin{proof}
The call tree has $T_r(2^{20})^{D_{\mathrm{rec}}-1}=T_r2^{200\bit(N)}$ leaves, and $2^{\bit(N)}\le2(N+1)$.
Every edge carries one probe and every probe queries $L$ once, so the number of queries is at most twice the number of leaves.
By \cref{eq:expert-count}, $P_{\mathrm{budget}}$ is polynomial in $N$, $K$ and $\bit(J)$, hence so is $T_r$.
\end{proof}

\subsection{Progress}
\label{app:progress}

Fix a hypothesis $(h,b)$ consistent with $L$ whose targets are $(J,K)$-sparse, and for every coordinate $i$ fix one atom with code value $b_i$ on $i$. Call these the \emph{true} atoms; their $\gamma$ is $d_i$.
The following quantities are used only in the analysis.
A call has a \emph{threshold} $t\ge0$ and a probability distribution $\pi_{\mathrm{true}}$ on the true atoms; the root starts with $t=0$, no pivot and $\pi_{\mathrm{true}}$ uniform.
A vector $x$ \emph{fits} $t$ if $d_i(x)\le t$ for all $i$. Let $\chi=19/60$.

At a probe with proposal $p$, the child may inherit the current $t$, or may be given $\hat t=\gamma_{\mathfrak c}(p)$ for the new pivot atom $\mathfrak c$, provided $\hat t\ge t$. Either choice is permitted only if $\pi_{\mathrm{true}}\{\gamma>\hat t\}\le\chi$. Here $\{\gamma>\hat t\}$ is the set of true atoms $v$ with $\gamma_v(p)>\hat t$; the first choice uses threshold $\hat t=t$.
In both cases the child's distribution is obtained by doubling the mass of the atoms with $\gamma_v(p)>\hat t$ and normalising. The normalising divisor is $1+\pi_{\mathrm{true}}\{\gamma>\hat t\}\in[1,79/60]$, so every single mass grows by a factor at most $2$ and shrinks by a factor at most $79/60$. These choices do not alter the executed child call; they specify how the analysis interprets it.

\begin{lemma}[Leaves]
\label{lem:leaf}
A call at level $0$ returns a vector that fits its threshold.
\end{lemma}
\begin{proof}
Let $t$ be the call's threshold. Suppose $d_i(x)>t$ for the returned median $x$ and some $i$. Then $d_i(P^{\mathrm{hist}}_\ell)>t$ for at least $D_{\mathrm{rec}}/2$ of the $D_{\mathrm{rec}}$ ancestor queries.
The threshold never decreases, so at each such query the mass of the true atom for $i$ was doubled, and it was divided by at most $79/60$ at every query.
Its final mass is therefore at least $2^{D_{\mathrm{rec}}/2}\bigl(60/79\bigr)^{D_{\mathrm{rec}}}/N$.
Since $(79/60)^5<4$ we have $2^{D_{\mathrm{rec}}/2}>(79/60)^{D_{\mathrm{rec}}}N$ for $D_{\mathrm{rec}}=10\bit(N)+1$, so the mass exceeds $1$, which is impossible.
\end{proof}

For expert quantities $(q_e)_e$, let $\mathcal A(q)$ be their average over experts whose two guessed atoms are independent $\pi_{\mathrm{true}}$-draws, with sign $h$ and the currently tracked pivot and threshold $t$.
Let $\mathcal F(q)$ be the average over three independent draws, the third serving as a pivot at the level of the last query received, namely $\ell_{\mathrm{lev}}$ for a call at level $\ell_{\mathrm{lev}}$. Put
\[
    \mathcal C=128\,\mathcal A+\mathcal F .
\]

\begin{lemma}[Progress]
\label{lem:progress}
If a call returns a vector that does not fit its threshold, then its report $r^{\mathrm{rep}}$ satisfies $\mathcal C(r^{\mathrm{rep}})\ge T$.
\end{lemma}
\begin{proof}
Let $t$ be the call's threshold. By \cref{lem:leaf} the call is not a leaf. We show that every probe satisfies
\begin{equation}
\label{eq:probe}
    \mathcal C(G+r^{\mathrm{merge}})\ \ge\ 7\cdot\one_{\{x\text{ does not fit }t\}}-1 .
\end{equation}
A median that does not fit $t$ requires at least $T/2$ probes whose $x$ does not fit $t$, so summing \cref{eq:probe} over the $T$ probes gives $\mathcal C(y-s)\ge7T/2-T=5T/2$ for the scores $s$ at entry and $y$ at exit. By \cref{eq:report}, $r^{\mathrm{rep}}_e\ge y_e-s_e-T/128$ for every expert, and $\mathcal C$ is an average with total mass $129$, so $\mathcal C(r^{\mathrm{rep}})\ge5T/2-129T/128\ge T$.

Suppose first that $x$ fits $t$. Each atom drawn from $\pi_{\mathrm{true}}$ is true, and if it attains the maximum in its expert's loss then $\gamma_u(p)\ge t\ge d_{i(u)}(x)$, so it earns $1$ by \cref{lem:true-guess}. The null option earns $0$ and is the only other option, so $\mathcal A(G)\ge0$, and $\mathcal F(G)\ge-1$ always. Reports are non-negative, so \cref{eq:probe} holds.

Now suppose $x$ does not fit $t$ and let $(r^{\mathrm{rep}})'$ be the child's report and $r^{\mathrm{merge}}$ the merged report.
For a candidate pivot atom $\mathfrak c$ write $\overline r^{\mathrm{rep}}_{\mathfrak c}$ for $\mathcal A((r^{\mathrm{rep}})')$ computed with the pivot $\mathfrak c$ at the new level, and let $\overline r^{\mathrm{rep}}$ be the average of $\overline r^{\mathrm{rep}}_{\mathfrak c}$ over an independent $\pi_{\mathrm{true}}$-draw of $\mathfrak c$.
The merge by maximum gives $\mathcal A(r^{\mathrm{merge}})\ge\mathcal A((r^{\mathrm{rep}})')$ and $\mathcal F(r^{\mathrm{merge}})\ge \overline r^{\mathrm{rep}}$, since $r^{\mathrm{merge}}$ merges the report of each new copy, which $\overline r^{\mathrm{rep}}$ averages, into its old copy, which $\mathcal F$ averages.

If the child was permitted to inherit $t$, then it did not fit $t$ and induction gives $\mathcal C((r^{\mathrm{rep}})')\ge2^{20}$ for the child's own averages, as the child is not the root. Each child pair probability is at most four times the corresponding parent probability, and each triple probability at most eight times the corresponding parent probability, so $512\,\mathcal A((r^{\mathrm{rep}})')+8\overline r^{\mathrm{rep}}\ge2^{20}$, which gives \cref{eq:probe} with room to spare.

Otherwise $\pi_{\mathrm{true}}\{\gamma>t\}>\chi$. Sort the true atoms by decreasing $\gamma_u(p)$ and include the entire tie at which their cumulative mass first reaches $\chi$. This upper tail has mass at least $\chi$; every atom $\mathfrak c$ in it has $\gamma_{\mathfrak c}(p)>t$ and $\pi_{\mathrm{true}}\{\gamma>\gamma_{\mathfrak c}(p)\}\le\chi$, so it is a permitted new threshold. Call these atoms \emph{admissible}.
Call such a $\mathfrak c$ a \emph{failure} if the child with pivot $\mathfrak c$ returns a vector that does not fit $\gamma_{\mathfrak c}(p)$. As above, a failure gives $512\,\overline r^{\mathrm{rep}}_{\mathfrak c}+8\overline r^{\mathrm{rep}}\ge2^{20}$, hence $\overline r^{\mathrm{rep}}_{\mathfrak c}+\overline r^{\mathrm{rep}}\ge1024$. The average of $\overline r^{\mathrm{rep}}_{\mathfrak c}+\overline r^{\mathrm{rep}}$ over $\mathfrak c$ is $2\overline r^{\mathrm{rep}}$, so the failures have mass at most $\overline r^{\mathrm{rep}}/512$.
Now let $e$ be an expert counted by $\mathcal A$, so that its threshold is $t$, and suppose that one of its two atoms is an admissible $\mathfrak c$ that is not a failure.
Since $\gamma_{\mathfrak c}(p)-t>0$, the null option does not attain the maximum in $\operatorname{loss}_e(p)$, so every option attaining it is a true atom $u$ of $e$ with $\gamma_u(p)\ge\gamma_{\mathfrak c}(p)$.
As $x$ fits $\gamma_{\mathfrak c}(p)$ and $\gamma_{\mathfrak c}(p)>t\ge0$, \cref{lem:true-guess} with $t'=\gamma_{\mathfrak c}(p)$ shows that each such $u$ earns $1$; hence $G_e=1$.
Since $G_e\ge-1$ always, $\mathcal A(G)$ is at least $1$ minus twice the probability that neither draw is an admissible non-failure.
Two independent draws both miss the admissible set with probability at most $(1-\chi)^2=(41/60)^2$, and at least one of them is a failure with probability at most $2\cdot \overline r^{\mathrm{rep}}/512$, so that probability is at most $(41/60)^2+\overline r^{\mathrm{rep}}/256$ and
\[
    \mathcal A(G)\ \ge\ 1-2(41/60)^2-\overline r^{\mathrm{rep}}/128 .
\]
Since $128\bigl(1-2(41/60)^2\bigr)>7$ and $\mathcal F(r^{\mathrm{merge}})\ge \overline r^{\mathrm{rep}}$ compensates the term $-\overline r^{\mathrm{rep}}/128$, and $\mathcal F(G)\ge-1$, \cref{eq:probe} follows.
\end{proof}

\subsection{The total weight}
\label{app:weights}

Copying scores can increase the total weight. We bound instead the cost of the reports passed upwards.

\begin{lemma}[Weight bound]
\label{lem:weights}
Let $\varpi_e=\beta^{s_e}$ be the weights at entry to a call and $W_{\mathrm{tot}}=\sum_e\varpi_e$. Its report $r^{\mathrm{rep}}$ satisfies $\sum_e\varpi_e(\beta^{r^{\mathrm{rep}}_e}-1)\le2^{-18}W_{\mathrm{tot}}$.
\end{lemma}
\begin{proof}
At a leaf all reports are $0$. For a call at level $\ell_{\mathrm{lev}}>0$ we argue by induction and consider one probe, writing $\varpi,W_{\mathrm{tot}}$ for the current weights.
Copying gives each expert at most two accounts in the child, each starting at the weight of its source, so the child's entry weight is at most $2W_{\mathrm{tot}}$ and, by induction, the child's report $(r^{\mathrm{rep}})'$ satisfies $\sum \varpi'_e(\beta^{((r^{\mathrm{rep}})')_e}-1)\le2^{-18}\cdot2W_{\mathrm{tot}}=2^{-17}W_{\mathrm{tot}}$, where $\varpi'$ are the child's entry weights.
Reports are non-negative and
\[
    \beta^{\max(u,v)}-1\le(\beta^u-1)+(\beta^v-1),
\]
so the merged report $r^{\mathrm{merge}}$ satisfies $\sum_e\varpi_e(\beta^{r^{\mathrm{merge}}_e}-1)\le2^{-17}W_{\mathrm{tot}}$, each account of the child being charged to its source.
For $G\in\{-1,0,1\}$ we have $\beta^G\le1+\tfrac1{33024}+\tfrac{257}{33024}G$. Writing the factor of one probe as $\beta^{G_e}+\beta^{G_e}(\beta^{r^{\mathrm{merge}}_e}-1)$, the linear part of the first summand has non-positive weighted sum by \cref{lem:optimality}, and the second is at most $\beta$ times the merged bound, since $\beta^G\le\beta$. So one probe multiplies the total weight by at most
\[
    1+\tfrac1{33024}+\beta\cdot2^{-17}<\exp\bigl(1/24576\bigr).
\]
Finally, by the cutoff in \cref{eq:report}, $\varpi_e(\beta^{r^{\mathrm{rep}}_e}-1)\le\beta^{-T/128}\beta^{y_e}$ for the final scores $y$, so relative to the entry weight the report costs at most
\[
    \exp\bigl(T/24576-T\ln\beta/128\bigr)\le2^{-18},
\]
using $\ln\beta\ge1/129$ and $T\ge10^6$.
\end{proof}

\begin{proposition}
\label{prop:correct}
The output $x$ of the algorithm satisfies $d_i(x)\le0$ for every hypothesis consistent with $L$ with $(J,K)$-sparse targets, and every $i$.
\end{proposition}
\begin{proof}
All entry weights at the root are $1$, so $W_{\mathrm{tot}}=E_{\mathrm{count}}$ there. If the output did not fit the root threshold $0$, then \cref{lem:progress} would give a report with $\mathcal C(r^{\mathrm{rep}})\ge T_r$, and since $\mathcal C$ has total mass $129$ some $r^{\mathrm{rep}}_e\ge T_r/129$, whence $\beta^{r^{\mathrm{rep}}_e}-1\le2^{-18}E_{\mathrm{count}}$ by \cref{lem:weights}. Taking logarithms and using $\ln\beta\ge1/129$,
\[
    T_r\le129^2\ln\bigl(1+2^{-18}E_{\mathrm{count}}\bigr)\le129^2P_{\mathrm{budget}}<65\,536\,P_{\mathrm{budget}} ,
\]
contradicting the choice of $T_r$. So the output fits the threshold $0$, which is the claim.
\end{proof}

\subsection{The proposal is short and sparse}
\label{app:sparsity}

It remains to compute each proposal. We first bound its length.

\begin{lemma}[Sparsity]
\label{lem:sparsity}
Every coordinate of every proposal, and hence of every vector returned by any call, is an integer that is a sum of at most $B_{\mathrm{sp}}=4KN(D_{\mathrm{rec}}+1)$ terms $\pm2^c$ with $0\le c\le m$.
\end{lemma}
\begin{proof}
Fix the proposal $p$. For every expert, join two coordinates by an edge if the two atoms attain the maximum in $\operatorname{loss}_e(p)$ together, and mark a coordinate if one of its atoms attains the maximum together with the null option.
Every connected component of the resulting graph carries a mark. Otherwise, translate all coordinates of the component by the same small amount $\tau$. All atoms of an expert have the same sign, so this changes $\gamma_u$ by $-h\tau$ for every atom in the component, which preserves every tie that is active, while strict losers remain strict for $\tau$ small.
The objective is then affine in $\tau$ near $0$ and minimal at $0$, so it is constant, and $\tau<0$ would give a lexicographically smaller minimiser.

For guessed atoms $u,v$, a mark gives $p_{i(u)}=z_u^{\mathrm{code}}-ht_e$ and an edge gives $p_{i(u)}-p_{i(v)}=z_u^{\mathrm{code}}-z_v^{\mathrm{code}}$.
Following a simple path of at most $N-1$ edges from any coordinate to a mark in its component, the differences of coordinates telescope, so the coordinate is a signed sum of at most $2N-1$ code values and $-ht_e$ for the marked expert $e$. If $e$ has an active pivot $\mathfrak c$ at level $j$ then $ht_e=z_{\mathfrak c}^{\mathrm{code}}-P^{\mathrm{hist}}_j(i(\mathfrak c))$ contributes one more code value and one coordinate of one ancestor query, and otherwise $t_e=0$.
A code value is a sum of at most $2K$ signed powers, so the at most $2N$ code values contribute at most $4KN$ of them, and the ancestor coordinate is itself of this form, at one level higher.
The dependence moves to strictly larger levels and terminates at $P^{\mathrm{hist}}_{D_{\mathrm{rec}}}=0$, so there are at most $D_{\mathrm{rec}}+1$ contributions.
Medians copy a coordinate of one input, so returned vectors obey the same bound.
\end{proof}

The tie graph used in the proof is never constructed.

\begin{remark}
\label{rem:exponents}
In particular, every query and the output have such a representation with all exponents at most $J+K$. The representation that \cref{lem:recover} computes has $O\bigl((NB_{\mathrm{sp}}+1)\bit(16B_{\mathrm{sp}})\bigr)$ terms per coordinate and exponents at most $J+K+\bit(16B_{\mathrm{sp}})+1$, so each of its exponents has binary length at most $\bit\bigl(J+K+\bit(16B_{\mathrm{sp}})+1\bigr)$.
\end{remark}

\subsection{Computing the proposal}
\label{app:local}

The objective is a weighted sum of maxima of affine functions whose slopes lie in $\{0,\pm e_1,\ldots,\pm e_N\}$.
We minimise it on a box, with the intercepts rounded, and show that this locates the exact minimiser.

\begin{lemma}[Stability]
\label{lem:stability}
Let $\Phi=\sum_e\varpi_e\max_o(s_o\cdot y-c_o)$ with non-negative weights and slopes as above, let $p$ be its lexicographically least minimiser, and let $\widetilde\Phi$ be obtained by changing each intercept by at most $\delta_{\mathrm{LP}}>0$.
Let $\widetilde p$ be the lexicographically least minimiser of $\widetilde\Phi$ on a box of radius $R_{\mathrm{box}}\ge2\delta_{\mathrm{LP}}$ around a centre $z$.
If $p$ lies in the box, or if $\norm{\widetilde p-z}\le R_{\mathrm{box}}/2$, then $\norm{\widetilde p-p}\le4N\delta_{\mathrm{LP}}$.
\end{lemma}
\begin{proof}
Let $d=\widetilde p-p$. Among the $N+1$ values $t=0,4\delta_{\mathrm{LP}},\ldots,4N\delta_{\mathrm{LP}}$ choose one such that no $\abs{d_i}$ lies strictly between $t$ and $t+4\delta_{\mathrm{LP}}$; this is possible as the corresponding open intervals are disjoint.
Put $d^{\mathrm{pert}}_i=\delta_{\mathrm{LP}}\sgn d_i$ if $\abs{d_i}>t$ and $d^{\mathrm{pert}}_i=0$ otherwise. Then $\widetilde p-d^{\mathrm{pert}}$ lies in the box, by interpolation if $p$ does, and by the spare half-radius otherwise.

We claim $\Phi(p+d^{\mathrm{pert}})+\widetilde\Phi(\widetilde p-d^{\mathrm{pert}})\le \Phi(p)+\widetilde\Phi(\widetilde p)$.
Here $a,b$ index options. Fix an expert and options $a,b$ attaining its maximum at $p+d^{\mathrm{pert}}$ and at $\widetilde p-d^{\mathrm{pert}}$. If $(s_a-s_b)\cdot d^{\mathrm{pert}}\le0$, use $a$ at $p$ and $b$ at $\widetilde p$ on the right-hand side, which only decreases it.
Otherwise $s_a\cdot d^{\mathrm{pert}}>s_b\cdot d^{\mathrm{pert}}$, and since the two slopes are unit vectors or zero and $d^{\mathrm{pert}}$ has entries in $\{0,\pm\delta_{\mathrm{LP}}\}$, the choice of $t$ gives $(s_a-s_b)\cdot d\ge4\delta_{\mathrm{LP}}\ge(s_a-s_b)\cdot d^{\mathrm{pert}}+2\delta_{\mathrm{LP}}$; use $b$ at $p$ and $a$ at $\widetilde p$, where the excess $2\delta_{\mathrm{LP}}$ pays for the two intercept changes.
Summing with the weights proves the claim, so both $p+d^{\mathrm{pert}}$ and $\widetilde p-d^{\mathrm{pert}}$ are again minimisers. At the first coordinate where $d^{\mathrm{pert}}$ is non-zero, one of them is lexicographically smaller than $p$ or than $\widetilde p$, so $d^{\mathrm{pert}}=0$ and $\norm d\le4N\delta_{\mathrm{LP}}$.
\end{proof}

For a box of radius $R_{\mathrm{box}}$ around $z$ and integer $s_{\mathrm{grid}}=R_{\mathrm{box}}/\delta_{\mathrm{LP}}$, an expert's \emph{type} is its list of three slopes and integer option losses after normalising at $z$, rounding down in units of $\delta_{\mathrm{LP}}$ and capping at $2s_{\mathrm{grid}}$.
There are at most $\bigl((2N+1)(2s_{\mathrm{grid}}+1)\bigr)^3$ types.

\begin{lemma}[Local solution]
\label{lem:local}
Given a box of radius $R_{\mathrm{box}}$ around $z$, an integer $s_{\mathrm{grid}}=R_{\mathrm{box}}/\delta_{\mathrm{LP}}$ and the total weight of every \emph{type}, one can compute the lexicographically least minimiser of the rounded objective on the box by linear programs whose numbers of variables and constraints are polynomial in $N$ and $s_{\mathrm{grid}}$, and whose binary length is polynomial in these and in the lengths of the type weights.
\end{lemma}
\begin{proof}
Subtract from every option of an expert its maximum at $z$, so that the options are $s_o\cdot(y-z)-d_o^{\mathrm{opt}}$ with $d_o^{\mathrm{opt}}\ge0$ and $\min_od_o^{\mathrm{opt}}=0$. Round each $d_o^{\mathrm{opt}}$ down to a multiple of $\delta_{\mathrm{LP}}$, which changes each intercept by at most $\delta_{\mathrm{LP}}$, and cap it at $2R_{\mathrm{box}}$.
Capping is harmless: in the box a capped option is at most $-R_{\mathrm{box}}$ and the option with $d_o^{\mathrm{opt}}=0$ is at least $-R_{\mathrm{box}}$.
Set $u=(y-z)/\delta_{\mathrm{LP}}$. In these units each expert contributes a multiple of $\max_{o\le3}(s_o\cdot u-c_o)$ with $c_o\in\{0,\ldots,2s_{\mathrm{grid}}\}$ integral and $\norm u\le s_{\mathrm{grid}}$, where the three options are the two atoms and the null option.
Introduce one variable per type, bounded below by its three forms, and minimise the sum with the type weights; then fix the optimum and minimise the coordinates in turn.
The lexicographically least minimiser $u$ is half-integral, so a binary search over half-integral bounds of polynomial length finds it.
To see this, let $\psi(x)=\min\{\{x\},\{-x\}\}\bigl(\{x\}-\{-x\}\bigr)$, where $\{x\}$ is the fractional part. It is odd, has period $1$, satisfies $\abs{\psi(x)}\le\min\{\{x\},\{-x\}\}$, and vanishes exactly at the half-integers.
Put $d^{\mathrm{pert}}_i=\psi(u_i)$. For a slope $s\in\{0,\pm e_1,\ldots,\pm e_N\}$ oddness gives $s\cdot d^{\mathrm{pert}}=\psi(s\cdot u)$, so if two options $a,b$ tie at $u$, then $s_a\cdot u-s_b\cdot u=c_a-c_b$ is an integer and periodicity gives $s_a\cdot d^{\mathrm{pert}}=s_b\cdot d^{\mathrm{pert}}$.
Hence for small $\tau>0$ every option that is maximal at $u$ remains maximal at $u\pm\tau d^{\mathrm{pert}}$, and the objective is affine in $\tau$ there. Both points lie in the box, because $\abs{u_i}+\abs{\psi(u_i)}\le s_{\mathrm{grid}}$ if $\abs{u_i}\le s_{\mathrm{grid}}$ and $s_{\mathrm{grid}}$ is an integer.
As $u$ is a minimiser, the objective is constant on this segment, and lexicographic minimality forces $d^{\mathrm{pert}}=0$, that is, $2u_i\in\Z$ for all $i$.
\end{proof}

\begin{lemma}[Scale recovery]
\label{lem:recover}
The exact proposal can be computed with $O\bigl((NB_{\mathrm{sp}}+1)(1+\bit(m))\bigr)$ calls to \cref{lem:local}, with $s_{\mathrm{grid}}$ polynomial in $N$ and $B_{\mathrm{sp}}$.
\end{lemma}
\begin{proof}
Maintain a grid width $Q_{\mathrm{grid}}=2^{\kappa_{\mathrm{grid}}}$ and a centre $z\in(Q_{\mathrm{grid}}\Z)^N$ with $\norm{p-z}\le9Q_{\mathrm{grid}}/16$.
Start with $z=0$ and $\kappa_{\mathrm{grid}}=m+u_{\mathrm{bits}}$ for $u_{\mathrm{bits}}=\bit(16B_{\mathrm{sp}})$, which is valid because $\norm p\le B_{\mathrm{sp}}2^m\le Q_{\mathrm{grid}}/16$ by \cref{lem:sparsity}.
For $0\le j\le\kappa_{\mathrm{grid}}$ run \cref{lem:local} with
\[
    R_{\mathrm{box}}=2^j,\quad b_{\mathrm{grid}}=2^{\max(j-u_{\mathrm{bits}},0)},\quad\delta_{\mathrm{LP}}=\frac{b_{\mathrm{grid}}}{64(N+1)},\quad s_{\mathrm{grid}}=64(N+1)2^{\min(j,u_{\mathrm{bits}})},
\]
and call the answer \emph{near} if $\norm{\widetilde p-z}\le R_{\mathrm{box}}/2$ and \emph{far} otherwise; at $j=\kappa_{\mathrm{grid}}$ declare near.
By \cref{lem:stability}, near implies $\norm{p-z}\le9R_{\mathrm{box}}/16$ and far implies $\norm{p-z}>7R_{\mathrm{box}}/16$, since otherwise the box would contain $p$ and force $\norm{\widetilde p-p}\le4N\delta_{\mathrm{LP}}\le b_{\mathrm{grid}}/16$.
If $j=0$ is near then $p=z$ by integrality. Otherwise bisect between a far index and a near index until they are adjacent, which takes $O(1+\bit(\kappa_{\mathrm{grid}}))$ calls and needs no monotonicity, and solve once more at the near index $j$. Rounding $\widetilde p$ to the nearest multiple of $b_{\mathrm{grid}}$ in each coordinate gives a new centre $z'$ with $\norm{p-z'}\le9b_{\mathrm{grid}}/16$. Before rounding, $\norm{\widetilde p-p}\le b_{\mathrm{grid}}/16$. If $b_{\mathrm{grid}}=1$, nearest-integer rounding is therefore exact because $p$ is integral.

Fix an expansion of each coordinate of $p$ into at most $B_{\mathrm{sp}}$ signed powers of two (\cref{lem:sparsity}). Each round that does not finish discovers a new digit: the far index $j-1$ gives $7R_{\mathrm{box}}/32<\norm{p-z}$. Suppose no term of these expansions has magnitude in $[b_{\mathrm{grid}},Q_{\mathrm{grid}})$.
Terms of magnitude at least $Q_{\mathrm{grid}}$ give a vector in $(Q_{\mathrm{grid}}\Z)^N$. The remaining terms give a remainder of norm at most $B_{\mathrm{sp}}b_{\mathrm{grid}}\le R_{\mathrm{box}}/16$, since a non-finishing round has $b_{\mathrm{grid}}>1$ and $2^{u_{\mathrm{bits}}}\ge16B_{\mathrm{sp}}$.
The vector of multiples is within $9Q_{\mathrm{grid}}/16+R_{\mathrm{box}}/16<Q_{\mathrm{grid}}$ of $z$, so it equals $z$. This contradicts the lower bound on $\norm{p-z}$.
The next round uses $Q_{\mathrm{grid}}'=b_{\mathrm{grid}}$, so the charged intervals $[b_{\mathrm{grid}},Q_{\mathrm{grid}})$ are disjoint and there are at most $NB_{\mathrm{sp}}+1$ rounds. After the first round $\kappa_{\mathrm{grid}}\le m$, and the initial bisection costs $O(1+\bit(m+u_{\mathrm{bits}}))=O(1+\bit(m)+NB_{\mathrm{sp}})$ calls.
Since $\norm{z'-z}\le R_{\mathrm{box}}+b_{\mathrm{grid}}$ and $R_{\mathrm{box}}/b_{\mathrm{grid}}\le2^{u_{\mathrm{bits}}}$, each new centre differs from the old one by a multiple of $b_{\mathrm{grid}}$ with at most $u_{\mathrm{bits}}+2$ binary digits, so it adds $O(1+u_{\mathrm{bits}})$ signed terms per coordinate.
\end{proof}

\subsection{Counting the experts}
\label{app:counting}

\Cref{lem:local} needs the total weight of each type, which we obtain without listing experts.
Fix a \emph{layout}: the sign, the two coordinates of the atoms, and the pivot coordinate and level if present. There are at most $2N^2\bigl(1+(D_{\mathrm{rec}}+1)N\bigr)$ layouts.
Write $u,v$ for the guessed atoms and $\mathfrak c$ for the pivot, with code values $z_u^{\mathrm{code}},z_v^{\mathrm{code}},z_{\mathfrak c}^{\mathrm{code}}$. Without a pivot take $z_{\mathfrak c}^{\mathrm{code}}=0$ and omit the history term. Let $u_0=64(N+1)$.
For an active expert with pivot level $j$, the excess of atom $u$ over the null option at $p$, multiplied by $u_0$, is
\[
    u_0h\,(z_u^{\mathrm{code}}-z_{\mathfrak c}^{\mathrm{code}})-u_0h\,\bigl(p_{i(u)}-P^{\mathrm{hist}}_j(i(\mathfrak c))\bigr),
\]
and the difference between the two guessed atoms cancels the pivot.
So all comparisons an expert of this layout makes are determined by the three integers
\[
    X_1=u_0h\,(z_u^{\mathrm{code}}-z_{\mathfrak c}^{\mathrm{code}}),\qquad X_2=u_0h\,(z_v^{\mathrm{code}}-z_{\mathfrak c}^{\mathrm{code}}),\qquad X_1-X_2,
\]
compared against thresholds from the recorded queries and feedback of completed probes and, for the current type, the tests whether one option exceeds another by at least $a\delta_{\mathrm{LP}}$ for integers $0\le a\le2s_{\mathrm{grid}}$. These thresholds are integral because $u_0\delta_{\mathrm{LP}}$ is integral.
Take the union $\mathcal S$ of these thresholds over all layouts, using both directions of each comparison to detect ties. Cut each axis at $\mathcal S\cup\{1-t:t\in\mathcal S\}$ into bins closed on the left, since $t\le-X_1$ means $X_1<1-t$. This gives at most $(2\card{\mathcal S}+1)^3$ \emph{cells}. Moving a pivot to another level preserves $X_1,X_2$ and the cell.
Thus corresponding copies have the same comparison outcomes in their respective layouts, which permits score replay.

The number of completed probes is polynomial by \cref{lem:probes}, the number of layouts is at most $2N^2(1+(D_{\mathrm{rec}}+1)N)$, and $s_{\mathrm{grid}}$ is polynomial by \cref{lem:recover}. Hence the number of generated cuts is polynomial in $N,K,\bit(m)$.
By \cref{rem:exponents,lem:recover}, queries and box centres have polynomially many signed terms with exponent lengths polynomial in these parameters. Multiplication by $u_0$ and addition of the offsets $a\delta_{\mathrm{LP}} u_0=a\,b_{\mathrm{grid}}$ of the type tests preserve these bounds. Thus the maximum cut sparsity $K_{\mathrm{cut}}$, including reflected cuts, and all cut exponent lengths are polynomially bounded. Put $\Gamma=K_{\mathrm{cut}}+2u_0$, which has the same bound.

Use six masks of length $m$ with at most $K$ ones each. Without a pivot fix the last two masks to zero, so each assignment is counted once.
Read them simultaneously from the least significant position: the letter at position $j$ is a vector of six bits.
For each finite endpoint, let $\zeta_j$ be the signed sum of its threshold terms at exponent $j<m$, and let $\zeta_{\mathrm{top}}$ be the contribution of its terms at exponents at least $m$, divided by $2^m$.
The endpoint gives a non-negativity test on an expression of the form
\[
    \sum_{j<m}2^j\bigl(f(\xi_j)+\zeta_j\bigr)+2^m\zeta_{\mathrm{top}},
\]
where $f(\xi_j)$ is the signed contribution of the letter, bounded by $2u_0$.

\begin{figure}[ht]
\centering
\begin{tikzpicture}[every node/.style={font=\small,align=center},box/.style={draw,inner sep=6pt}]
\node[box] (input) at (0,0) {Six input bits $\xi_j$\\six carries and six one-counts};
\node[box] (output) at (7,0) {Updated carries and one-counts\\reject if a capacity or fixed bit fails};
\draw[->] (input) -- node[above]{$\zeta_j$} (output);
\node[box] (gap) at (0,-1.5) {Zero-threshold run\\$\nu$ positions};
\node[box] (jump) at (7,-1.5) {$\displaystyle\Pi^\nu v=\sum_{j<d_{\mathrm{jump}}}\binom{\nu-m_0}j\Lambda^j\Pi^{m_0}v$};
\draw[->] (gap) -- node[above]{accelerate} (jump);
\end{tikzpicture}
\caption{A digit transition and the long-gap jump of \cref{lem:jump}, for $\nu>m_0$.}
\Description{One letter updates six carries and six counts. A block of positions with no threshold digits is handled by a single power of the same transition matrix.}
\label{fig:search-automaton}
\end{figure}
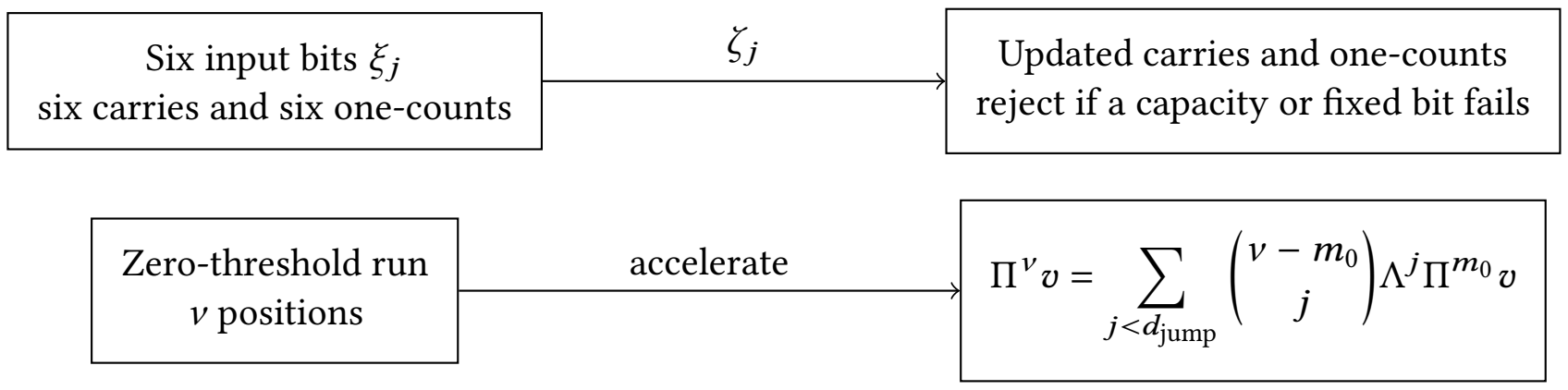

\begin{lemma}[Digit automaton]
\label{lem:automaton}
For every layout and every generated cell there is a deterministic automaton with $Q_{\mathrm{aut}}=(K+1)^6(2\Gamma+1)^6$ states that reads code assignments letter by letter and accepts exactly those in the cell. The state count $Q_{\mathrm{aut}}$ is polynomial in $N,K,\bit(m)$ and does not grow with the uncompressed mask length $m$.
\end{lemma}
\begin{proof}
Running the carry $C'_{\mathrm{carry}}=\lfloor(C_{\mathrm{carry}}+f(\xi_j)+\zeta_j)/2\rfloor$ from $C_{\mathrm{carry}}=0$, the discarded bits form a non-negative remainder below the next place value, so the endpoint test reduces to checking the non-negativity of $C_{\mathrm{carry}}+\zeta_{\mathrm{top}}$ at the end.
As $\abs{C_{\mathrm{carry}}}\le\Gamma$, clipping $\zeta_{\mathrm{top}}$ to $[-\Gamma-1,\Gamma]$ preserves non-negativity.
The automaton keeps six carries and six counts of ones (\cref{fig:search-automaton}). It rejects letters that exceed a capacity or set a fixed bit. Unbounded endpoints impose no test.
\end{proof}

\begin{lemma}[Long gaps]
\label{lem:jump}
Let $\Pi$ be the transition matrix of the automaton of \cref{lem:automaton} on a position that carries no digit of a threshold, and let $\Lambda=\Pi-I$, $b_0=\bit(\Gamma)$, $d_{\mathrm{jump}}=6K+1$ and $m_0=b_0d_{\mathrm{jump}}$.
Then $\Lambda^{d_{\mathrm{jump}}}\Pi^{m_0}v=0$ for every integer vector $v$. Consequently, for every $\nu>m_0$,
\[
    \Pi^\nu v=\sum_{j<d_{\mathrm{jump}}}\binom{\nu-m_0}j\Lambda^j\Pi^{m_0}v ,
\]
which costs $O\bigl((b_0+1)d_{\mathrm{jump}}\bigr)$ vector updates whatever the value of $\nu$.
\end{lemma}
\begin{proof}
Call the total unused capacity of a state its rank, at most $6K$. Only the zero letter preserves the rank, and repeating it halves every carry with rounding down, so after $b_0$ steps all carries are fixed.
For a function $f$ on automaton states, if $f$ vanishes on all ranks below $j$, then so does $\Pi f$, and from a state of rank $j$ only the all-zero continuation contributes, so $\Pi^{b_0}\Lambda f$ vanishes on all ranks at most $j$. Iterating from $j=0$ to $6K$ and using that $\Pi$ and $\Lambda$ commute gives the claim.
The formula is the binomial expansion of $\Pi^{\nu-m_0}=(I+\Lambda)^{\nu-m_0}$, in which all terms with $j\ge d_{\mathrm{jump}}$ vanish.
\end{proof}

\begin{lemma}[Counting]
\label{lem:counting}
The number of code assignments in a cell generated by the algorithm can be computed in time polynomial in $N$, $K$ and $\bit(m)$.
\end{lemma}
\begin{proof}
The generated cuts have polynomially bounded number, sparsity and exponent lengths, as established above. Propagate a vector of counts from the accepting states of the automaton of \cref{lem:automaton} backwards through the $m$ positions, one vector update per position.
At most $6K_{\mathrm{cut}}$ positions carry a digit of a threshold. Sort them, and treat each gap between them in one step by \cref{lem:jump}.
The propagated vectors count accepted continuations, so their entries are at most the number $(m+1)^{6K}$ of code assignments. Within one jump, a matrix-vector product with $\Pi$ sums over the $64$ letters, so the entries of $\Lambda^j\Pi^{m_0}v$ are at most $65^{j}64^{m_0}$ times the largest entry of $v$, and the binomial coefficients are at most $m^{d_{\mathrm{jump}}}$. Compute them by the same short products as in \cref{app:experts}, returning zero for $j>\nu-m_0$. So all intermediate numbers have $O\bigl(K(b_0+\bit(m))\bigr)$ bits.
\end{proof}

In a fixed layout and cell the comparisons at completed probes determine all past gains. They also determine the gains of each copy in its own layout because the cuts are shared. Replaying the copies and merges from score zero therefore gives the common score.
Since the algorithm records every probe with its query, feedback and child links, this replay calls neither $L$ nor the minimiser.

\mypar{Score bound}
Since $128\mid T_{\mathrm{probe}}$, all scores and reports are integers. Each probe adds a gain of magnitude at most $1$ and at most one child report, bounded by the positive part of the child's score change. Inductively, any prefix changes a score by at most the number of probes it uses, including descendants. Copying preserves scores, so $\abs s\le P_{\mathrm{tot}}$ for the total number $P_{\mathrm{tot}}$ of probes (\cref{lem:probes}).

This score bound controls the weight lengths. The identity
\[
    (129/128)^s=129^{P_{\mathrm{tot}}+s}\,128^{P_{\mathrm{tot}}-s}\,16512^{-P_{\mathrm{tot}}}\qquad\text{for } \abs s\le P_{\mathrm{tot}}
\]
expresses each weight as a ratio of integers of $O(P_{\mathrm{tot}})$ bits. Multiplying by the number of code assignments in the cell and summing over cells and layouts gives the weight of each type in polynomial time.

\begin{proof}[Proof of \cref{thm:search}]
Correctness is \cref{prop:correct} and the number of queries is \cref{lem:probes}.
By \cref{lem:sparsity,rem:exponents} every query and the output are computed as sums of $O\bigl((NB_{\mathrm{sp}}+1)\bit(16B_{\mathrm{sp}})\bigr)$ signed powers of two with exponents at most $m+\bit(16B_{\mathrm{sp}})+1$, where $B_{\mathrm{sp}}=4KN(D_{\mathrm{rec}}+1)$.
Since $m=J+K$ and $D_{\mathrm{rec}}=O(\log(2N))$, the exponents are at most $J+K+O(\log(NK+2))$ and these representations have polynomial length in $N$, $K$ and $\bit(J)$.
By \cref{lem:recover,lem:local,lem:counting} each proposal is computed in polynomial time.
\end{proof}

\section{Parity, Liminf and Limsup Objectives}
\label{app:priority}

We prove \cref{thm:priority}. After rescaling rational labels, all three objectives are special cases of priority games. They differ only in how states are ordered and rewarded (\cref{app:priority-games}).
We approximate a priority game by a game with state-dependent stopping probabilities, with lower ranks stopping with much smaller probability (\cref{app:ordered,app:several-discounts}), following the approach of Asadi, Chatterjee, Saona and Svoboda~\cite[Theorem~18]{ACSS2024}.
This is followed by a reduction to a uniform discount in \cref{app:state-discounts}, so that the algorithm is used unchanged. \Cref{app:lean} describes the Lean verification, including the strategy transfer for transition labels.

\mypar{Reduction to labels in the unit interval}
For liminf and limsup we first reduce arbitrary rational labels to $[0,1]$. Let $L_{\mathrm{in}}$ be the binary input length. Each label $c$ satisfies $|c|<2^{L_{\mathrm{in}}}$, so $c'=(c+2^{L_{\mathrm{in}}})/2^{L_{\mathrm{in}}+1}$ lies in $[0,1]$. This increasing affine map commutes with liminf and limsup, expectation and the two players' optimisations. Thus an estimate $\hat v'$ with error at most $2^{-(a+L_{\mathrm{in}}+1)}$ gives $2^{L_{\mathrm{in}}+1}\hat v'-2^{L_{\mathrm{in}}}\one$ with error at most $2^{-a}$. Each new fraction uses $O(L_{\mathrm{in}})$ bits, so the reduction produces at most $O(L_{\mathrm{in}}^2)$ bits.

\subsection{Priority games}
\label{app:priority-games}

A \emph{priority game} is a concurrent game as in \cref{sec:intro} whose states $1<2<\dots<n$ are ordered by \emph{rank} and carry rewards $r_1,\ldots,r_n\in[0,1]$.
For a play $s_0,s_1,\ldots$ let $I_\infty$ be the set of states visited infinitely often. The payoff is $r_{\max I_\infty}$, the reward of the highest recurring rank.
These are the priority games of Karelović and Zielonka~\cite{KZ2015}, who show that they have values. We write $v$ for the vector of values.

\mypar{Parity}
For a parity objective in which Max wins if the least priority seen infinitely often is even, order the states by decreasing priority, breaking ties arbitrarily (tied states have equal rewards), and let $r_i=1$ if the priority of $i$ is even and $r_i=0$ otherwise.
The highest recurring rank then has the least recurring priority. For the convention with the largest priority, order by increasing priority instead.

\mypar{Liminf and limsup}
For the objective $\liminf_tc(s_t)$ of state labels $c(i)\in[0,1]$, order the states by decreasing label and let $r_i=c(i)$.
Since there are finitely many labels, the liminf of a play is the least recurring label, which is the reward of the highest recurring rank.
For $\limsup_tc(s_t)$ order by increasing label. Again ties may be broken arbitrarily.

\mypar{Transition labels}
Redirect the probability of each transition $(i,\alpha,\beta,j)$ to a new state carrying its label. Both players have a single action there, leading to $j$ with probability one. Rank the new states above the original ones and order them by the objective. Give the original states reward $0$. Some new state recurs infinitely often, so only new states determine the payoff. Inserting or deleting the forced steps in observed histories transfers strategies in either direction, preserving the distribution of the original plays and hence both players' guarantees. We add at most one state per transition entry.

\subsection{Ordered limits}
\label{app:ordered}

For stopping probabilities $\lambda=(\lambda_1,\ldots,\lambda_n)\in(0,1]^n$, consider the game that stops in state $i$ with probability $\lambda_i$, paying $r_i$, and otherwise plays one round.
Writing $F_i(x)=\val\bigl[\sum_j\trans(i,\alpha,\beta)(j)\,x_j\bigr]_{\alpha,\beta}$, its values $w(\lambda)$ are the unique solution of
\begin{equation}
\label{eq:state-discount}
    w_i=\lambda_ir_i+(1-\lambda_i)\,F_i(w) ,
\end{equation}
since the right-hand side contracts the maximum norm by $1-\min_i\lambda_i$.
Moreover, both players have optimal stationary strategies: choose an optimal mixed action in each local matrix game at the fixed point $w(\lambda)$; iterating \cref{eq:state-discount} shows that these guarantee $w(\lambda)$ against every strategy of the opponent, because the play survives $t$ rounds with probability at most $(1-\min_i\lambda_i)^t$.
The order of limits matters: if a play alternates between states $1$ and $2$ with rewards $0$ and $1$, the payoff is $1$, but from state $1$ the stopping game pays $(1-\lambda_1)\lambda_2/(\lambda_1+(1-\lambda_1)\lambda_2)$, which tends to $1/2$ if $\lambda_1=\lambda_2\to0$ and to $1$ if $\lambda_1\to0$ first.

For parity objectives, characterisations of the value by iterated limits of this kind go back to de Alfaro, Henzinger and Majumdar~\cite{AHM2003} and Gimbert and Zielonka~\cite{GZ2005}.

\begin{lemma}
\label{lem:ordered}
$v=\lim_{\lambda_n\downarrow0}\cdots\lim_{\lambda_1\downarrow0}w(\lambda)$.
\end{lemma}
\begin{proof}
For $0\le k\le n$ and $y\in[0,1]^{\{k+1,\ldots,n\}}$ let $V_k(y)$ be the vector of values of the game in which states $1,\ldots,k$ follow the priority rule and the first visit to a state $j>k$ ends the play with payoff $y_j$. So $V_0(y)=y$ and $V_n=v$.
Each $V_k$ is monotone and non-expansive in $y$, because changing the terminal payoffs changes the payoff of every play by at most the largest change.
By the nearest fixed point theorem of Karelović and Zielonka~\cite[Theorem~11 of the full version]{KZ2015}, $V_k(y)=V_{k-1}(p_{\mathrm{fix}}(y),y)$, where $p_{\mathrm{fix}}(y)$ is the fixed point nearest to $r_k$ of the map $f_y(t)=F_k\bigl(V_{k-1}(t,y)\bigr)$ on $[0,1]$, and $(t,y)$ sets the terminal payoff of state $k$ to $t$.

\emph{One limit selects the nearest fixed point.}
Fix $y$ and for $0<\varepsilon<1$ let $t_\varepsilon$ be the solution of $t=\varepsilon r_k+(1-\varepsilon)f_y(t)$.
The map $f_y$ is continuous, monotone and non-expansive, so its fixed points form a non-empty closed interval.
If $r_k$ lies in it then $t_\varepsilon=r_k=p_{\mathrm{fix}}(y)$. If $r_k<p_{\mathrm{fix}}(y)$, then $r_k=f_y(p_{\mathrm{fix}}(y))-(p_{\mathrm{fix}}(y)-r_k)\le f_y(r_k)\le f_y(p_{\mathrm{fix}}(y))=p_{\mathrm{fix}}(y)$, so $f_y$ and its convex combination with $r_k$ map $[r_k,p_{\mathrm{fix}}(y)]$ into itself, and $t_\varepsilon$ lies in this interval. The case $r_k>p_{\mathrm{fix}}(y)$ is symmetric.
Every limit point of $t_\varepsilon$ as $\varepsilon\downarrow0$ is a fixed point of $f_y$ between $r_k$ and $p_{\mathrm{fix}}(y)$, which can only be $p_{\mathrm{fix}}(y)$. So $t_\varepsilon\to p_{\mathrm{fix}}(y)$.

\emph{Induction.}
We show for $k=1,\ldots,n$: after sending $\lambda_1,\ldots,\lambda_{k-1}$ to $0$ in this order, the vector of values is $V_{k-1}(y)$, where $y\in[0,1]^{\{k,\ldots,n\}}$ is the unique solution of $y_j=\lambda_jr_j+(1-\lambda_j)F_j\bigl(V_{k-1}(y)\bigr)$ for $j\ge k$. For $k=1$ this is \cref{eq:state-discount}, since $V_0(y)=y$.

In the step, set $\varepsilon=\lambda_k$. The equation for $j=k$ is solved by $t_\varepsilon(y)$, with $y$ now indexed by $\{k+1,\ldots,n\}$. The scalar argument above gives $t_\varepsilon(y)\to p_{\mathrm{fix}}(y)$ for fixed $y$, so $\Phi_\varepsilon(y)=V_{k-1}(t_\varepsilon(y),y)$ tends to $\Phi_0(y)=V_k(y)$. Each $\Phi_\varepsilon$ is non-expansive: for $d=\abs{t_\varepsilon(y)-t_\varepsilon(y')}$ we have $d\le(1-\varepsilon)\max\{d,\norm{y-y'}\}$, hence $d\le\norm{y-y'}$.

For $k<n$ the remaining map $G_\varepsilon(y)_j=\lambda_jr_j+(1-\lambda_j)F_j(\Phi_\varepsilon(y))$ for $j>k$ contracts by the factor $1-\lambda_{>k}$, where $\lambda_{>k}=\min_{j>k}\lambda_j>0$, and converges pointwise to $G_0$, defined with $\Phi_0=V_k$. Their fixed points satisfy $\norm{y_\varepsilon-y_0}\le\norm{G_\varepsilon(y_0)-G_0(y_0)}/\lambda_{>k}\to0$, so $\Phi_\varepsilon(y_\varepsilon)\to V_k(y_0)$, and $y_0$ solves the equations of the claim for $k+1$.
This completes the induction, and at $k=n$ only the scalar step remains.
Lean also proves the identification of $V_k$ with the game values for every $k$ (\cref{app:lean}).
\end{proof}

\subsection{A finite choice of stopping probabilities}
\label{app:several-discounts}

We extend the determinant argument of \cref{app:discount} to several variables, as Asadi, Chatterjee, Saona and Svoboda~\cite[Theorem~18]{ACSS2024} do for stateful discounting.
Let $h\in\N$, let $N_0$ and $R_{\mathrm{stat}}$ be as in \cref{app:discount}, and define the scalar coefficient bound $U_h$ and the remaining bounds by
\[
    U_h=h+1+n\bigl(\bit(n)+\bit(N_0)+2\bigr),\quad
    B_h=R_{\mathrm{stat}}\bigl(\bit(R_{\mathrm{stat}})+U_h\bigr),\quad
    m=n(R_{\mathrm{stat}}+1),\quad
    T=B_h+U_h+\bit(R_{\mathrm{stat}}+1)+2 .
\]

\begin{proposition}
\label{prop:several-discounts}
If $0<\lambda_n\le2^{-T}$ and $0<\lambda_i\le\lambda_{i+1}^{m+1}$ for $1\le i<n$, then $\norm{w(\lambda)-v}\le2^{-h}$.
In particular this holds for $\lambda_i=2^{-M_0}+(1-2^{-M_0})2^{-M_i}$, where $M_n=T+1$ and $M_i=(m+1)M_{i+1}+1$ for $0\le i<n$, and these exponents have polynomial binary length.
\end{proposition}
\begin{proof}
Fix a state $s$ and a threshold $z=l\,2^{-h}\in[0,1]$. As in \cref{app:discount}, consider the matrix $W$ with a row for every pure stationary strategy of Max and a column for every one of Min, whose entry for a pair with transition matrix $P$ is $2^h\det E_s-l\det E$, where
\[
    E=N_0\bigl(I-(I-\operatorname{diag}(\lambda))P\bigr)
\]
and $E_s$ is $E$ with column $s$ replaced by $N_0\operatorname{diag}(\lambda)\,r$. The matrix $E$ is invertible with positive determinant, by continuity from $\lambda=\one$, and by Cramer's rule the sign of the entry is the sign of the value of the pair at $s$ minus $z$.
As in \cref{lem:mixing}, if $w_s(\lambda)>z$ then Max wins strictly in $W$, that is, the system $x\ge0$, $W^\top x\ge\one$ is feasible, and if $w_s(\lambda)<z$ then Min wins strictly.

The entries of $W$ are integer polynomials in $\lambda_1,\ldots,\lambda_n$.
Measure a polynomial by the sum of the absolute values of its coefficients; this norm is submultiplicative.
Every $\lambda_i$ occurs only in row $i$ of $E$ and $E_s$, whose entries have norm at most $3N_0$, so the entries of $W$ have degree at most one in each variable and norm at most $2^{h+1}n!(3N_0)^n\le2^{U_h}$.

If the system is feasible, it has a solution at which $R_{\mathrm{stat}}$ linearly independent rows are tight, because the constraints $x\ge0$ make the feasible region pointed. Cramer's rule for these rows gives $x=p/q$. Writing the system as $Fx\ge b$ with generic right-hand side $b$, the solution is valid if and only if $q\ne0$, $p_j/q\ge0$ for all $j$ and $(Fp-bq)/q\ge0$, which depends only on the signs of $q$, of the $p_j$ and of the entries of $Fp-bq$.
The determinants $q$ and $p_j$ have degree at most $R_{\mathrm{stat}}$ in each variable and norm at most $R_{\mathrm{stat}}!\,2^{R_{\mathrm{stat}}U_h}\le2^{B_h}$, so each of these sign tests is an integer polynomial of degree at most $R_{\mathrm{stat}}+1\le m$ in each variable and norm at most $(R_{\mathrm{stat}}+1)2^{U_h+B_h}\le2^{T-1}$.

A non-zero such polynomial has constant sign on the region of the proposition.
Indeed, let $\lambda^e$ be its lexicographically least monomial, comparing the exponent of $\lambda_1$ first. For any other monomial $\lambda^{e'}$, at the first index $j$ where they differ $e'_j\ge e_j+1$, and every later exponent drops by at most $m$, so
\[
    \lambda^{e'}/\lambda^e\le\lambda_j\prod_{l>j}\lambda_l^{-m}\le\lambda_n\le2^{-T},
\]
using $\lambda_i\lambda_{i+1}^{-m}\le\lambda_{i+1}$ repeatedly. As the coefficient of $\lambda^e$ is a non-zero integer, the remaining terms contribute at most $2^{T-1}2^{-T}=1/2$ of $\abs{\lambda^e}$.
Hence each choice of tight rows is valid either everywhere or nowhere in the region. In particular, if Max wins strictly at one point of the region, the same certificate shows that Max wins strictly at every point.

If two values $w_s(\lambda)$ and $w_s(\lambda')$ in the region differed by more than $2^{-h}$, some threshold $z=l2^{-h}$ would lie strictly between them. Max would win strictly at the point with the larger value, hence at every point, while Min wins strictly at the point with the smaller value, which is impossible.
So all values $w_s(\lambda)$ in the region lie in a closed interval of length $2^{-h}$.

It remains to pass to the iterated limit of \cref{lem:ordered}. Let $I_s$ be this closed interval and put $u^{(0)}=w$. Define
\[
    u^{(k)}(\lambda_{k+1},\ldots,\lambda_n)=\lim_{\lambda_k\downarrow0}u^{(k-1)}(\lambda_k,\ldots,\lambda_n).
\]
The proof of \cref{lem:ordered} shows that these limits exist for all positive arguments and that $u^{(n)}=v$.
We show by induction on $k$ that $u^{(k)}_s$ lies in the interval $I_s$ if its arguments satisfy those constraints of the proposition that involve only them; the case $k=0$ was shown above. For fixed admissible $\lambda_{k+1},\ldots,\lambda_n$, every sufficiently small $\lambda_k>0$ satisfies $\lambda_k\le\lambda_{k+1}^{m+1}$ (or $\lambda_n\le2^{-T}$ if $k=n$), so by the induction hypothesis $u^{(k-1)}_s(\lambda_k,\ldots,\lambda_n)\in I_s$ for all such $\lambda_k$, and since $I_s$ is closed also $u^{(k)}_s\in I_s$. Hence $v_s\in I_s$.
For the last claim, $2^{-M_0}\le2^{-M_i}$ gives $2^{-M_i}<\lambda_i\le2^{1-M_i}$ for $1\le i\le n$. Hence $\lambda_n\le2^{-T}$ and $\lambda_i\le2^{-(m+1)M_{i+1}}<\lambda_{i+1}^{m+1}$ for $i<n$. Moreover $M_i\le(T+1)(m+2)^{n-i}$, so $\bit(M_i)\le\bit(T+1)+n\bit(m+2)$, which is polynomial because $\bit(R_{\mathrm{stat}})$ is at most $n$ times the bit length of the number of actions.
\end{proof}

\subsection{Stopping probabilities that depend on the state}
\label{app:state-discounts}

Stopping probabilities of the form in \cref{prop:several-discounts} need no change to the algorithm: they reduce to a single discount.
Given $\nu\in[0,1]^n$, add for every state $i$ an absorbing copy $\bar\imath$ with reward $r_i$, and let state $i$ move to $\bar\imath$ with probability $\nu_i$ and otherwise to $\trans(i,\alpha,\beta)$; all rewards in state $i$ are $r_i$.
In this game with $2n$ states and the discount $\lambda$, the value of $\bar\imath$ is $r_i$, so the values $w$ at the original states satisfy
\[
    w_i=\lambda r_i+(1-\lambda)\bigl(\nu_ir_i+(1-\nu_i)F_i(w)\bigr)=\lambda_ir_i+(1-\lambda_i)F_i(w),\qquad\lambda_i=\lambda+(1-\lambda)\nu_i ,
\]
using $\val[cU+d]=c\val U+d$ for $c\ge0$. This is \cref{eq:state-discount}, whose solution is unique.
With $\lambda=2^{-M_0}$ and $\nu_i=2^{-M_i}$ as in \cref{prop:several-discounts}, every transition probability of the new game is an input probability times $1-2^{-M_i}$, or equals $2^{-M_i}$ or $1$. As $M_i<M_0$ for $i\ge1$, the new game has the common denominator $N_02^{M_0}$, which we use in place of $N_0$ in \cref{sec:main-proof}. Multiplied by it, the probabilities and rewards become products of input integers with $2^{M_0}-2^{M_0-M_i}$, $2^{M_0-M_i}$ or $2^{M_0}$, so the entries of the scaled residuals of \cref{eq:scaled} are again integers given by short lists of signed powers of two, and the margin of \cref{sec:main-proof} only grows.

\begin{proof}[Proof of \cref{thm:priority}]
Given a priority game and $a\in\N$, compute $M_0,\ldots,M_n$ by \cref{prop:several-discounts} with $h=a+1$, and run the algorithm of \cref{sec:main-proof} with $M=M_0$ and precision $a+1$ on the game with $2n$ states above.
It returns $\hat v$ with $\norm{\hat v-w(\lambda)}\le2^{-(a+1)}$ at the original states, and \cref{prop:several-discounts} gives $\norm{w(\lambda)-v}\le2^{-(a+1)}$, so $\norm{\hat v-v}\le2^{-a}$.
The orderings and rewards of \cref{app:priority-games} are computed in polynomial time, by sorting priorities or comparing labels, and the transformation for transition labels adds polynomially many states.

The matrix $W$, its bases and the polynomials of \cref{prop:several-discounts} occur only in the analysis. The algorithm computes $N_0$, $R_{\mathrm{stat}}$, $U_h$, $B_h$, $m$, $T$ and the exponents $M_i$ as binary integers of polynomial length, and stores the common denominator $N_02^{M_0}$ as the pair $(N_0,M_0)$. The bounds from \cref{sec:main-proof} then apply.
\end{proof}

\section{Formalisation in Lean}
\label{app:lean}

Lean verifies the approximation guarantees of \cref{thm:main,thm:priority}. Strategies for both players establish the value identities for discounted~\cite{S1953}, limit-average~\cite{MN1981} and priority games~\cite[Theorem~11 of the full version]{KZ2015}. For each strategy pair Lean constructs a probability measure on infinite plays and checks its finite marginals. Bounded convergence identifies the expectations with path integrals. In particular, the limit average is the liminf of the averages on each play.
The development is available at \url{https://github.com/pazz/2026-concurrent-games-in-ptime-lean}.

\mypar{From the input to the answer}
The input gives fractions in binary and $a$ in unary. The exponent $M$ is supplied in binary or computed by \cref{lem:discount}. Reachability targets have reward one and become absorbing. Lean checks transition masses and rewards after clearing denominators, and bounds the output length and the error of each estimate $u_i2^{-(a+3)}$ in \cref{thm:main}.

\mypar{The timed search}
Both searches use \lean{Live} (\cref{app:search}) on sparse integer queries (\cref{lem:sparsity}). For real $p$ and integer targets, $L(\lfloor p\rfloor)$ rounds deficits up for $h=1$ and down for $h=-1$, preserving non-negative maximisers and ties.
For \cref{thm:search} the oracle receives signed words. Lean charges for the exchange, whose number of queries and word lengths are bounded in \cref{lem:probes,lem:sparsity,rem:exponents}, and excludes the oracle computation. An even vote counts the first entry twice. This fixes the median without another query. Ties matter because later queries depend on earlier answers. The theorem \lean{Joint.timed_eq} identifies the vector of numerators in the metered search with the one in the mathematical proof.

\mypar{Sequential cost}
Lean sums charges on the branch taken, including every member of each batch. Each outer query determines the matrix of its inner search. Counting costs depend on automaton size, digit runs and matrix products (\cref{lem:automaton,lem:jump,lem:counting}). LP costs depend on dimensions, coefficient lengths and rescaling iterations (\cref{lem:local,lem:recover}). Lean bounds the intermediate matrices and LP iterates. Sequential scans for indexed access and cubic arithmetic on bounded words give a polynomial total.

\mypar{Priority games}
Consider the reduction in \cref{app:state-discounts}. At state $i$ the jump probability $2^{-M_i}$ leaves a fraction $1-2^{-M_i}$ for the original successors. Clearing denominators for a transition of probability $c/N_0$ gives
\[
 N_0 2^{M_0}(1-2^{-M_i})\,c/N_0 = 2^{M_0}c - 2^{M_0-M_i}c .
\]
The evaluator stores two shifts of $c$, at most doubling the term count. Lean bounds the binary lengths of the shifts in the original input size and checks the matrix entries for every query. The solver uses precision $a+1$ and returns numerators at scale $2^{-(a+4)}$.

\mypar{From labels to ranks}
Let $L_{\mathrm{in}}$ be the binary input length.
The rank of a state or transition is the number of states or transitions preceding it, with ties broken by input position, so Lean ranks from $0$ to $n-1$ where \cref{app:priority-games} uses $1,\ldots,n$. Priorities and liminf labels are sorted in decreasing order, limsup labels in increasing order. Even priorities pay one and odd priorities zero. Lean checks every path payoff and charges $O(L_{\mathrm{in}}^5)$ for sorting $L_{\mathrm{in}}$ bits by pairwise comparisons. For state labels Lean transfers both strategies and the law of every finite history under the permutation. Lean keeps the common action sets at inserted states, but all moves there induce the same transition, which replaces the single actions of \cref{app:priority-games}. Either player can fix a move there, since certificates use only state histories.

For signed rational labels the rescaling in \cref{app:priority} costs $O(L_{\mathrm{in}}^5)$ before sorting and solving an instance of $O(L_{\mathrm{in}}^2)$ bits. Each reply word $u$ represents $(u-2^{L_{\mathrm{in}}+a+4})2^{-(a+4)}$ in the original units.

\mypar{Scope}
Lean bounds sequential costs including input and output. The bit-machine implementation of the primitives remains unverified. The script \lean{checks/Paper.lean} checks that each proof module contributes to \cref{tab:lean}. The proofs replay from an empty kernel environment with only \lean{propext}, \lean{Classical.choice} and \lean{Quot.sound}.

\begin{table}[!htbp]
\caption{Statements and their formalisation. All names omit the prefix \lean{PriceGames}. Declaration names are the exact Lean identifiers and keep the vocabulary of the formalisation.}
\label{tab:lean}
\footnotesize
\renewcommand{\arraystretch}{1.21}
\begin{tabular}{@{}>{\raggedright\arraybackslash}p{.32\linewidth}@{\hspace{.02\linewidth}}>{\raggedright\arraybackslash}p{.66\linewidth}@{}}
\toprule
Statement & Lean declarations\\
\midrule
\multicolumn{2}{@{}l}{\emph{Game semantics and discount bound}}\\
Finite laws and expectations & \lean{Plays.cylinder}, \lean{Plays.discounted}, \lean{Plays.mean}, \lean{Plays.hitting}\\
Ranks and original labels & \lean{Plays.ranked}, \lean{Plays.state}, \lean{Plays.edge}, \lean{Plays.parity}\\
Signed label expectations & \lean{Plays.signed_state}, \lean{Plays.signed_edge}\\
Discounted strategies & \lean{Shapley.converges}, \lean{Shapley.stationary}, \lean{Shapley.identification}\\
Strategic discounted value & \lean{RationalInput.discounted_value}\\
\cref{lem:discount,prop:discount} & \lean{Patience.small_discounts}, \lean{Patience.rate}, \lean{Mean.identification}, \lean{Mean.determined}\\
Sizes of $M$ and $k$ & \lean{Rises.exponent_width}, \lean{Rises.precision_le}\\
\midrule
\multicolumn{2}{@{}l}{\emph{Search (\cref{app:search})}}\\
\cref{thm:search} & \lean{Live.extremal}, \lean{Live.solves}\\
Sparse oracle interface & \lean{SparseSearch.records}, \lean{SparseSearch.billed}\\
Standalone sparse search & \lean{SparseSearch.sparse_search}, \lean{SparseSearch.arbitrary}\\
Integer queries & \lean{Live.IntegerSearch.extremal}, \lean{Live.IntegerSearch.restrict}\\
\cref{app:experts}, counts & \lean{Binary.card_code}, \lean{Gap.bin_ok}\\
\cref{lem:probes,lem:weights} & \lean{SparseSearch.records}, \lean{Live.probes}, \lean{Live.liveBudget}\\
\cref{lem:progress} & \lean{Live.pair_charge}, \lean{Live.amortize}, \lean{Live.failure}\\
Scores and rational weights & \lean{Live.Accounts.scores}, \lean{Live.Accounts.weight}\\
\cref{lem:sparsity} & \lean{Bids.vertex_bound}, \lean{Live.IntegerSearch.support}, \lean{Live.IntegerSearch.terms_eq}\\
\cref{lem:stability}, $p$ in the box & \lean{Market.exchange}, \lean{Market.price_stability}\\
\cref{lem:stability}, both cases, objective of \cref{lem:local} & \lean{Market.boxed_error}\\
\cref{lem:local} & \lean{Local.half_integral}, \lean{Local.optimum_price}\\
\cref{lem:recover}, correctness & \lean{Local.via_small}, \lean{Scale.bisect_ok}, \lean{Scale.recover_from_LPs}\\
\cref{lem:automaton,lem:counting}, correctness & \lean{Gap.count_masks}, \lean{Gap.cell_count}\\
Grouping by cells & \lean{Cells.table_sum}, \lean{Gap.weighted}\\
Replay of copied scores & \lean{Live.Replay.records_length}, \lean{Live.Replay.cell_replay}\\
\cref{lem:jump} & \lean{Gap.nilpotent}, \lean{Gap.jump_ok}\\
\midrule
\multicolumn{2}{@{}l}{\emph{Bounds and local signs (\cref{sec:bounds,sec:signs})}}\\
\cref{lem:slopes,lem:short-bounds} &\lean{Rises.Curve.robustPair}, \lean{Rises.Grid.robustLower}\\
Exact $2\times 2$ test (\cref{sec:signs}) & \lean{Rises.Minor.integer_sign}\\
\cref{eq:lp}, rounding & \lean{Sign.Threshold.rounded_entry}\\
\cref{lem:signs} & \lean{Sign.Threshold.UnitMargin.test_spec}, \lean{Rises.Unit.column_eq}\\
\cref{eq:scaled} & \lean{Rises.Unit.scaled}, \lean{Rises.Unit.query_eq}\\
Search and numerator size & \lean{Rises.Unit.sandwich}, \lean{Rises.Unit.answer_le}\\
\midrule
\multicolumn{2}{@{}l}{\emph{Main theorem}}\\
\cref{thm:main}(1) &\lean{Rises.Unit.discounted}, \lean{RationalInput.discounted}\\
\cref{thm:main}(2) & \lean{Rises.Unit.meanPayoff}, \lean{RationalInput.meanPayoff}\\
\cref{thm:main}(3) & \lean{Rises.Unit.reachability}, \lean{RationalInput.reachability}\\
Input and size & \lean{RationalInput.accepts_game}, \lean{RationalInput.linear_length}\\
Clearing and cutoff & \lean{RationalInput.products}, \lean{RationalInput.power_width}\\
Metered search & \lean{Joint.timed_eq}, \lean{RationalInput.jobs}, \lean{RationalInput.polynomial}\\
\bottomrule
\end{tabular}
\end{table}

\begin{table}[!htbp]
\ContinuedFloat
\caption[]{Statements and their formalisation (continued). All names omit the prefix \lean{PriceGames}.}
\footnotesize
\renewcommand{\arraystretch}{1.21}
\begin{tabular}{@{}>{\raggedright\arraybackslash}p{.32\linewidth}@{\hspace{.02\linewidth}}>{\raggedright\arraybackslash}p{.66\linewidth}@{}}
\toprule
Statement & Lean declarations\\
\midrule
\multicolumn{2}{@{}l}{\emph{Priority reductions (\cref{app:priority})}}\\
\cref{app:priority-games}, state labels & \lean{Priority.Path.parity}, \lean{Priority.Path.liminf_eq}, \lean{Priority.Path.limsup_eq}\\
Transition labels & \lean{Priority.Path.even}, \lean{Priority.Path.transition}\\
Transition histories & \lean{Priority.Transfer.law_insert}, \lean{Priority.Transfer.realised}\\
Expected transition payoff & \lean{Priority.Transfer.limits}, \lean{Priority.Transfer.extend_payoff}\\
Fixed moves and restriction & \lean{Priority.Stopping.forced}, \lean{Priority.Transfer.restrict_payoff}\\
Transfer of guarantees & \lean{Priority.Transfer.guarantees}, \lean{Priority.Transfer.values}\\
Expected priority payoff & \lean{Priority.decomposition}, \lean{Priority.limits}, \lean{Priority.realised}\\
Strategies and stopping games & \lean{Priority.Stopping.guarantees}, \lean{Priority.Stopping.identification}\\
Infinite game & \lean{Priority.Stopping.determined}\\
\cref{lem:ordered}, one limit & \lean{Nearest.sol_tendsto}, \lean{Ordered.step}\\
\cref{lem:ordered}, endpoints & \lean{Ordered.W_zero}, \lean{Ordered.W_last}, \lean{Priority.Stopping.W_zero_eq}\\
\cref{prop:several-discounts}, sign tests & \lean{Priority.Bounded.same}, \lean{Priority.Basis.propagate}\\
Diameter and ordered limits & \lean{Priority.diameter}, \lean{Priority.through_limits}, \lean{Priority.Stopping.several}\\
Choice of exponents & \lean{Priority.schedule}, \lean{Priority.exponent_width}, \lean{Priority.schedule_width}\\
\cref{app:state-discounts} & \lean{Priority.Stopping.equation}, \lean{Priority.Stopping.unique}, \lean{Priority.Stopping.solve}\\
Sparsity in the doubled game & \lean{Priority.Stopping.sparse_data}, \lean{Priority.Stopping.scaled}\\
Estimate for the recursion & \lean{Priority.Stopping.approximate}\\
Estimate for the game value & \lean{Priority.Stopping.approximate_value}\\
Transition inputs and error & \lean{Priority.Transfer.common}, \lean{Priority.Transfer.approximate_value}\\
Shifted coefficients & \lean{Priority.Costed.represents}, \lean{Priority.Costed.schedule_size}\\
Metered reduction & \lean{Priority.Costed.jobs}, \lean{Priority.Costed.correct}\\
Encoding the ranks & \lean{Priority.EdgeInput.pack}, \lean{Priority.EdgeInput.ranks_size}\\
Input length and denominator & \lean{Priority.EdgeInput.linear_length}, \lean{Priority.EdgeInput.den_width}\\
Expansion of the edges & \lean{Priority.EdgeInput.encoded}\\
Polynomial cost & \lean{Priority.Binary.Solver.polynomial}\\
Binary priority algorithms & \lean{Priority.Binary.state_value}, \lean{Priority.Binary.transition_value}\\
Order and ties & \lean{Priority.Sorting.bijective}, \lean{Priority.Sorting.sorted}, \lean{Priority.Sorting.stable}\\
Comparison and cost & \lean{Priority.Sorting.product_size}, \lean{Priority.Sorting.billed_eq}, \lean{Priority.Sorting.bit_time}\\
Payoffs after sorting & \lean{Priority.Unranked.state_paths}, \lean{Priority.Unranked.edge_paths}\\
Unranked inputs & \lean{Priority.Unranked.state_value}, \lean{Priority.Unranked.transition_value}\\
Input length and total cost & \lean{Priority.Unranked.linear_length}, \lean{Priority.Unranked.polynomial}\\
Renaming histories & \lean{Priority.Rename.law_eq}, \lean{Priority.Rename.payoff_eq}\\
Original state game & \lean{Priority.Rename.values}, \lean{Priority.Rename.state_value}\\
Signed state labels & \lean{Priority.Rename.signed_realised}, \lean{Priority.Rename.signed_value}\\
Signed labels and length & \lean{Priority.Signed.exact_word}, \lean{Priority.Signed.expansion}\\
Rescaled path payoffs & \lean{Priority.Signed.state_realised}, \lean{Priority.Signed.edge_realised}\\
Signed game values & \lean{Priority.Signed.state_value}, \lean{Priority.Signed.transition_value}\\
Rescaling and total cost & \lean{Priority.Signed.preparation}, \lean{Priority.Signed.polynomial}\\
\bottomrule
\end{tabular}
\end{table}

\end{document}